\pdfoutput=1
\RequirePackage{fix-cm}
\documentclass[twocolumn,epjc3]{epjc_arxiv}

\smartqed

\RequirePackage{graphicx}
\RequirePackage{mathptmx}
\RequirePackage{amsmath,amssymb}
\RequirePackage{booktabs}
\RequirePackage[numbers,sort&compress]{natbib}
\RequirePackage{microtype}
\RequirePackage{flushend}
\RequirePackage[colorlinks=true,citecolor=blue,urlcolor=blue,linkcolor=blue]{hyperref}

\journalname{Eur. Phys. J. C}
\def\makeheadbox{\relax}

\AtBeginDocument{%
  \setlength{\abovedisplayskip}{3.6pt plus 0.8pt minus 0.8pt}%
  \setlength{\belowdisplayskip}{3.6pt plus 0.8pt minus 0.8pt}%
  \setlength{\abovedisplayshortskip}{2.0pt plus 0.8pt minus 0.8pt}%
  \setlength{\belowdisplayshortskip}{2.0pt plus 0.8pt minus 0.8pt}%
}

\newcommand{\dd}{\mathrm{d}}
\newcommand{\Rcal}{\mathcal{R}}
\newcommand{\Ccal}{\mathcal{C}}
\newcommand{\Vcal}{\mathcal{V}}
\newcommand{\Hred}{\mathcal{H}^{\mathrm{red}}}
\newcommand{\SR}{S_{\mathrm{R}}}
\newcommand{\SHW}{S_{\mathrm{HW}}}
\newcommand{\Slift}{S_{\mathrm{lift}}}
\newcommand{\Slump}{S_{\mathrm{lump}}}

\begin{document}

\title{Auxiliary-Field Discretization of Four-Dimensional $R^2$ Regge Gravity: Variational Response and Lorentzian Dynamics}
\titlerunning{Auxiliary-field discretization of 4D $R^2$ Regge gravity}

\author{Zhifu Gao\thanksref{addr1}
        \and
        Hui Wang\thanksref{e1,addr2}
        \and
        Luiz C. Garcia de Andrade\thanksref{addr3}
        \and
        Zhoujian Cao\thanksref{addr4}
        \and
        Na Wang\thanksref{addr1}}

\thankstext{e1}{e-mail: wanghuiycu@163.com (corresponding author)}
\authorrunning{Z. Gao et al.}

\institute{Xinjiang Astronomical Observatory, Chinese Academy of Sciences, 150 Science-1 Street, Urumqi, Xinjiang 830011, China \label{addr1}
           \and
           Department of Physics and Electronic Engineering, Yuncheng University, Yuncheng, Shanxi, China \label{addr2}
           \and
           State University of Rio de Janeiro (UERJ), Rio de Janeiro, Brazil \label{addr3}
           \and
           Institute for Frontiers in Astronomy and Astrophysics, Beijing Normal University, Beijing 102206, China \label{addr4}}

\date{\today}

\maketitle

\begin{abstract}
Higher-curvature actions in four-dimensional Regge gravity can share identical classical backgrounds while differing markedly in their variational response. We analyze a consistent piecewise-affine ($P_1$) auxiliary-field discretization of $R + \lambda R^2$ Regge gravity against the barycentric Hamber--Williams hinge-square action, area-weighted hinge variants, and a strictly local mass-lumped comparator at fixed physical coupling. An exact four-dimensional barycentric cubature identity decomposes the hinge-square excess over the $P_1$ lift into a nonnegative residual separating sectional curvature and mesh anisotropy from the projected Ricci scalar. Across warped four-tori and flat tensor benchmarks, every direct hinge-squaring scheme approaches a finite non-$R^2$ limit with severe spurious transverse-traceless (TT) response, whereas nodal lifting suppresses TT contamination by four to five orders of magnitude, achieves fourth-order axial accuracy, and outperforms mass lumping by factors of $6\text{--}19$ on smooth conformal Hessians. We also characterize an $h^{-2}$ inert-refinement divergence and Nyquist gauge aliasing on one-sided Kuhn meshes. On a refined $45$-edge $S_6$-symmetric four-sphere sharing identical backgrounds and first variations, interior-edge elimination proves a positive-semidefinite stiffness excess ($\Hred_{\mathrm{HW}} \succeq \Hred_{\mathrm{lift}}$) that suppresses static shape susceptibilities by up to $17.2\%$ at $\lambda\Lambda = 0.03$ and persists under finite asymmetric deformations. Finally, implementing the Dyer--Hinterbichler mixed boundary action on real Lorentzian triangulations recovers boundary-completed Hessians to $0.003\%$, isolates wrap-seam oscillations, and converges at second order under fixed proper-time slicing to an exact 4D Starobinsky vacuum cosmology coupling rotation and boost hinges.
\end{abstract}

\section{Introduction}
\label{sec:intro}

Regge calculus formulates general relativity intrinsically on piecewise-flat simplicial manifolds through edge lengths and codimension-two hinge deficits~\cite{Regge1961,WilliamsTuckey1992,ReggeWilliams2000}. Quadratic curvature operators are central to effective gravitational field theories, Starobinsky inflation, and lattice quantum gravity~\cite{Stelle1977,Starobinsky1980,RocekWilliams1981,HamberWilliams1984,HamberWilliams1985,Berg1985,Berg1986,HamberWilliams1986,HamberReview2009,HamberBook2009}. Already in continuum $f(R) = R - 2\Lambda + \lambda R^2$ gravity, constant-curvature solutions ($R = 4\Lambda$) are independent of $\lambda$, whereas linearized perturbations and static responses depend directly on $\lambda$~\cite{SotiriouFaraoni2010,DeFeliceTsujikawa2010,NojiriOdintsov2011}. In simplicial gravity this distinction is sharper: while the Einstein--Hilbert action is canonically given by the distributional Regge curvature measure~\cite{CheegerMullerSchrader1984}, squaring curvature requires converting hinge-supported deficits into a square-integrable scalar density.

In the Hamber--Williams action, each triangular hinge is assigned a local four-volume and squared hinge curvatures are summed directly~\cite{HamberWilliams1984,HamberWilliams1986,Loll1998}, raising continuum-limit issues also familiar from causal dynamical triangulations~\cite{AmbjornEtAl2012,Loll2020}. Because hinge deficits probe sectional curvature normal to each triangle, hinge-by-hinge squaring mixes Riemann-squared ($R_{\mu\nu\rho\sigma}^2$) with $R^2$~\cite{HamberWilliams1984,HamberWilliams1986}, while barycentric volume partitions introduce $O(1)$ mesh anisotropy and non-metric edge-sampling errors~\cite{Eliezer1989}. To isolate scalar curvature, one can use circumcentric/Voronoi dual-cell vertex averages~\cite{McDonaldMiller2008,GentleEtAl2009} or---motivated by finite-element Regge curvature~\cite{Christiansen2011,Gawlik2020,Christiansen2024,GopalakrishnanEtAl2024,GawlikNeunteufel2025,GawlikNeunteufel2026} and numerical-relativity reconstructions~\cite{Brewin1998,Gentle2002}---lift the Regge measure into the continuous piecewise-affine ($P_1$) space via an auxiliary nodal scalar. This mirrors the mixed scalar-tensor boundary formulation of $f(R)$ gravity~\cite{York1972,GibbonsHawking1977,HartleSorkin1981,DyerHinterbichler2009,GuarnizoCastanedaTejeiro2010}, while row-sum mass lumping yields a strictly local barycentric-dual vertex square~\cite{McDonaldMiller2008}. From simplicial coarse graining and broken discrete diffeomorphisms~\cite{BarrettRocekWilliams1999,DittrichFreidelSpeziale2007,BahrDittrichBroken2009,BahrDittrichImproved2009,BahrDittrichAngle2010,DittrichSteinhaus2014,DittrichKaminskiSteinhaus2014,AsanteDittrichHaggard2018}, a viable discrete $R^2$ action must reproduce not only symmetric backgrounds, but also effective variational responses after eliminating internal edges.

Here we develop and benchmark a unified auxiliary-field discretization of four-dimensional $R + \lambda R^2$ Regge gravity at fixed physical coupling, comparing the consistent $P_1$ Riesz lift $\Slift$, the strictly local lumped action $\Slump$, the barycentric Hamber--Williams hinge square $\SHW$, and area-weighted hinge variants. Four principal results emerge: (i) an exact four-dimensional barycentric cubature identity isolates the non-$R^2$ hinge variance $\Ccal_h^{\mathrm{HW}} - \Ccal_h^{\mathrm{lift}} \ge 0$, explaining why direct hinge-squaring schemes approach finite wrong continuum limits with severe spurious TT response while nodal lifting recovers pure $R^2$ Hessians cleanly; (ii) we establish two structural lattice bounds---an $h^{-2}$ inert-subdivision divergence (the simplicial analogue of conical-defect regularization~\cite{FursaevSolodukhin1995}) and Nyquist gauge aliasing on one-sided Kuhn meshes; (iii) on a refined $S_6$-symmetric four-sphere with identical $\SHW$ and $\Slift$ backgrounds and first variations, Schur elimination proves $\Hred_{\mathrm{HW}} \succeq \Hred_{\mathrm{lift}}$, suppressing static shape susceptibilities even under finite asymmetric deformations; and (iv) extending the Dyer--Hinterbichler mixed boundary action~\cite{DyerHinterbichler2009} to real Lorentzian triangulations~\cite{Sorkin1975,Sorkin2019,AsanteDittrichPadua2021,JercherSteinhaus2024} isolates wrap-seam oscillations and converges at second order to an exact four-dimensional Starobinsky vacuum cosmology, complementing our standard-Regge reduction~\cite{GaoWangAndrade2026}.

Section~\ref{sec:actions} defines the actions, Ward identity, four-dimensional projection identity, and error decompositions. Section~\ref{sec:torus} benchmarks four-torus reconstruction, Hessians, tensor sectors, and Fourier spectra. Section~\ref{sec:subdivision} analyzes inert subdivision and transverse regularization, Sec.~\ref{sec:sphere} evaluates four-sphere stiffness ordering and susceptibilities, Sec.~\ref{sec:lorentzian} treats Lorentzian mixed-boundary dynamics and Starobinsky cosmology, and Sec.~\ref{sec:conclusions} presents discussion and conclusions; formal derivations and exact certificates appear in \ref{app:technical}.

\section{Discrete curvature-square actions and the four-dimensional projection identity}
\label{sec:actions}

\subsection{Standard Regge and barycentric hinge-square actions}
\label{sec:hwbaseline}

Let $\mathcal{K}_h$ be an oriented, nondegenerate, closed Euclidean four-dimensional simplicial complex parameterized by edge lengths $\ell_e$ obeying the simplex inequalities. Each triangular hinge $f$ has area $A_f$, deficit angle
\begin{equation}\label{eq:deficit}
\delta_f = 2\pi - \sum_{\sigma\supset f} \vartheta_{\sigma f},
\end{equation}
and hinge curvature measure $\mu_f = 2 A_f \delta_f$, where $\vartheta_{\sigma f}$ is the interior dihedral angle of four-simplex $\sigma$ at $f$ and $V_\sigma$ is its four-volume. With continuum normalization $(16\pi G)^{-1}\int \sqrt{g}\,(R - 2\Lambda)\,\dd^4 x$, the Regge action is
\begin{equation}\label{eq:regge}
\SR = \frac{1}{16\pi G}\left(\sum_f \mu_f - 2\Lambda \sum_\sigma V_\sigma\right).
\end{equation}
On a closed complex, the flat-simplex Schl\"afli identity $\sum_f A_f\,\dd\delta_f = 0$ removes all dihedral-angle variations from $\dd\SR$, leaving
\begin{equation}\label{eq:dregge}
16\pi G\,\dd\SR = 2\sum_f \delta_f\,\dd A_f - 2\Lambda\,\dd V, \qquad V = \sum_\sigma V_\sigma.
\end{equation}

To construct a hinge-based curvature-square functional, we choose a positive volume partition satisfying $\sum_f \Vcal_f = V$. Our baseline hinge comparator uses the barycentric allocation
\begin{equation}\label{eq:bary}
\Vcal_f = \frac{1}{10}\sum_{\sigma\supset f} V_\sigma,
\end{equation}
which divides each four-simplex equally among its ten triangular hinges (area-weighted allocations are tested in Sec.~\ref{sec:tensorlinear}; barycentric volumes differ from circumcentric Voronoi duals on distorted simplices~\cite{Eliezer1989,Loll1998}). Defining the diagonal weight matrix $W = \operatorname{diag}(\Vcal_f)$ and local hinge curvature estimator $\Rcal_f = \mu_f/\Vcal_f = 2A_f\delta_f/\Vcal_f$, the barycentric Hamber--Williams functional is~\cite{HamberWilliams1984,HamberWilliams1986}
\begin{equation}\label{eq:Rf}
\Ccal_h^{\mathrm{HW}} = \sum_f \Vcal_f \Rcal_f^2 = \mu^T W^{-1} \mu = 4\sum_f \frac{A_f^2 \delta_f^2}{\Vcal_f},
\end{equation}
giving the fixed-coupling action ($\lambda$ of dimension length squared)
\begin{equation}\label{eq:hwaction}
\SHW = \SR + \frac{\lambda}{16\pi G}\,\Ccal_h^{\mathrm{HW}}.
\end{equation}
Its first variation reads
\begin{equation}\label{eq:dC}
\dd\Ccal_h^{\mathrm{HW}} = \sum_f \left( 2\Rcal_f\,\dd\mu_f - \Rcal_f^2\,\dd\Vcal_f \right).
\end{equation}
Unlike $\dd\SR$, individual dihedral-angle variations inside $\dd\mu_f$ no longer cancel via the Schl\"afli identity, and hinge-volume derivatives enter directly. Around any flat zero-deficit background, the first variation vanishes and the second variation reduces to the nonnegative hinge-diagonal quadratic form
\begin{equation}\label{eq:hess-flat}
\dd^2\Ccal_h^{\mathrm{HW}} = 2\,(\dd\mu)^T W^{-1}(\dd\mu) = 8\sum_f \frac{[\dd(A_f\delta_f)]^2}{\Vcal_f} \ge 0.
\end{equation}

\subsection{Continuous $P_1$ curvature lift, mass lumping, and scale Ward identity}
\label{sec:lift}

Instead of squaring curvature hinge by hinge, we lift the distributional Regge curvature measure into the continuous piecewise-affine ($P_1$) finite-element space $W_h$ on $\mathcal{K}_h$~\cite{Christiansen2024,GopalakrishnanEtAl2024,GawlikNeunteufel2025}. With nodal hat basis $\{\varphi_i\}$, discrete Regge volume measure $\dd V_h$, and symmetric positive-definite consistent mass matrix $M_{ij} = \int_{\mathcal{K}_h} \varphi_i \varphi_j\,\dd V_h$, the $L^2(\dd V_h)$ Riesz representative $R_h^{\mathrm{lift}} \in W_h$ satisfies
\begin{equation}\label{eq:lifting}
\int_{\mathcal{K}_h} R_h^{\mathrm{lift}} v_h\,\dd V_h = 2\sum_f \delta_f \int_f v_h\,\dd A, \qquad \forall v_h \in W_h.
\end{equation}
Letting $(T_c)_{fi} = 1/3$ for vertices $i \in f$ (and $0$ otherwise) denote the triangle-centroid averaging matrix, affine restriction gives $\int_f \varphi_i\,\dd A = A_f/3$, so the nodal load vector is $b = T_c^T \mu$. In nodal coordinates $r \in \mathbb{R}^{N_v}$,
\begin{equation}\label{eq:mass}
M r = b = T_c^T \mu, \qquad \Ccal_h^{\mathrm{lift}} = r^T M r = b^T M^{-1} b,
\end{equation}
which defines the consistent lifted action
\begin{equation}\label{eq:newaction}
\Slift = \SR + \frac{\lambda}{16\pi G}\,\Ccal_h^{\mathrm{lift}}.
\end{equation}
Eliminating $r$ leaves a nonlocal pure-metric functional because $M^{-1}$ is dense~\cite{DittrichKaminskiSteinhaus2014}, whereas retaining the nodal field as an auxiliary scalar restores a strictly local quadratic action (Sec.~\ref{sec:mixedboundary_main}).

As a strictly local nodal comparator that avoids inverting $M$, we also consider row-sum mass lumping $M_L = \operatorname{diag}(M\mathbf{1})$, whose entries $(M_L)_{ii} = \frac{1}{5}\sum_{\sigma\ni i} V_\sigma$ equal the barycentric dual four-volumes of the vertices. The resulting lumped curvature and action,
\begin{align}\label{eq:lumpeddef}
(M_L^{-1} b)_i &= \frac{\frac{2}{3}\sum_{f\ni i} A_f\delta_f}{\frac{1}{5}\sum_{\sigma\ni i} V_\sigma}, \qquad \Ccal_h^{\mathrm{lump}} = b^T M_L^{-1} b, \nonumber\\
\Slump &= \SR + \frac{\lambda}{16\pi G}\,\Ccal_h^{\mathrm{lump}},
\end{align}
provide the barycentric-dual counterpart of Voronoi vertex scalar-curvature reconstructions~\cite{McDonaldMiller2008,GentleEtAl2009}. Since $M_L - M \succeq 0$ is a weighted graph Laplacian with nonnegative off-diagonal weights in $M$, the inequality $\Ccal_h^{\mathrm{lump}} \le \Ccal_h^{\mathrm{lift}}$ holds identically on every admissible complex.

Along any smooth geometric variation, differentiating $r = M^{-1} b$ yields
\begin{align}
\dd\Ccal_h^{\mathrm{lift}} &= 2r^T \dd b - r^T (\dd M) r, \label{eq:liftvar}\\
\dd^2\Ccal_h^{\mathrm{lift}} &= 2(\dd b - \dd M\, r)^T M^{-1} (\dd b - \dd M\, r) \nonumber\\
&\quad + 2r^T \dd^2 b - r^T (\dd^2 M) r, \label{eq:liftvar2}
\end{align}
with analogous expressions for $\Ccal_h^{\mathrm{lump}}$ upon replacing $M$ by $M_L$. Around a flat Euclidean background ($b = r = 0$), Eq.~\eqref{eq:liftvar2} reduces to
\begin{equation}\label{eq:liftflat}
\dd^2\Ccal_h^{\mathrm{lift}} = 2\,(\dd b)^T M^{-1}(\dd b) \ge 0.
\end{equation}

All three curvature-square functionals possess exact four-dimensional scale invariance. Under uniform edge rescaling $\ell_e \mapsto t\ell_e$ at fixed $\lambda$, areas and $b$ scale as $t^2$, volumes and mass matrices scale as $t^4$, and deficits remain invariant, so each $\Ccal_h$ is homogeneous of degree zero:
\begin{equation}\label{eq:wardC}
\sum_e \ell_e \frac{\partial\Ccal_h}{\partial\ell_e} = 0.
\end{equation}
Varying the closed-complex action bracket $B = \sum_f \mu_f - 2\Lambda V + \lambda\Ccal_h$ along the uniform scaling direction therefore enforces the exact global trace Ward identity at every stationary point:
\begin{equation}\label{eq:wardtrace}
2\sum_f A_f\delta_f = 4\Lambda V.
\end{equation}
On the equilateral boundary of a regular five-simplex (six four-simplices, 20 hinges, 15 equal edges of length $\ell$ and deficit $\delta_4 = 2\pi - 3\arccos(1/4)$), all three functionals give the same scale-invariant value $\Ccal_h^{\mathrm{equil}} = 4800\,\delta_4^2/\sqrt{5} \approx 11642.1839$. Permutation symmetry and Eq.~\eqref{eq:wardC} force all 15 first derivatives of $\Ccal_h$ to vanish identically, leaving the stationary edge length $\ell_R^2 = 40\sqrt{3/5}\,\delta_4/\Lambda$ independent of $\lambda$ and confining all $R^2$ response to the 14 shape modes (Supplemental Sec.~S1).

\subsection{Barycentric four-dimensional projection identity and error decompositions}
\label{sec:projidentity}

For the barycentric partition~\eqref{eq:bary}, an exact four-dimensional simplex cubature identity links $\Ccal_h^{\mathrm{HW}}$, $\Ccal_h^{\mathrm{lift}}$, and $\Ccal_h^{\mathrm{lump}}$. Denoting by $\overline{v}_f = (T_c v)_f$ the triangle-centroid average of any $v_h \in W_h$, exact $P_1$ integration on a four-simplex (derived in \ref{app:proj_subdiv}) yields
\begin{equation}\label{eq:quadexact}
\int_\sigma v_h^2\,\dd V_h = \frac{V_\sigma}{10}\sum_{f\subset\sigma}\overline{v}_f^{\,2} \qquad \forall v_h \in P_1(\sigma),
\end{equation}
so the consistent mass matrix factorizes identically as $M = T_c^T W T_c$. Consequently, the consistent $P_1$ lift is the unique $W$-weighted least-squares projection of the hinge curvature estimator $\Rcal_f$ onto $\mathrm{ran}(T_c)$:
\begin{align}\label{eq:residual}
\Ccal_h^{\mathrm{HW}} - \Ccal_h^{\mathrm{lift}}
&= \min_{v_h \in W_h} \sum_\sigma \frac{V_\sigma}{10}\sum_{f\subset\sigma} (\Rcal_f - \overline{v}_f)^2 \nonumber\\
&= \sum_\sigma \frac{V_\sigma}{10}\sum_{f\subset\sigma} \bigl(\Rcal_f - \overline{(R_h^{\mathrm{lift}})}_f\bigr)^2 \ge 0.
\end{align}
Together with $M_L \succeq M$, this establishes the strict ordering $\Ccal_h^{\mathrm{lump}} \le \Ccal_h^{\mathrm{lift}} \le \Ccal_h^{\mathrm{HW}}$ on every admissible complex, while preserving total integrated curvature ($\int_{\mathcal{K}_h} R_h^{\mathrm{lift}}\,\dd V_h = \sum_f \mu_f$) and vanishing identically on flat Regge metrics. Across general spacetime dimensions $d$, the diagonal $P_1$ mass coefficient matches the equal-weight codimension-two hinge-average coefficient if and only if $d=4$. Although specific to the barycentric allocation~\eqref{eq:bary}, Eq.~\eqref{eq:residual} plays a central structural role: it isolates the hinge-level variance of sectional curvatures $\Rcal_f$ around the trace-projected nodal scalar curvature $R_h^{\mathrm{lift}}$.

To compare $\Ccal_h^{\mathrm{lift}}$ with a smooth continuum scalar curvature target $R$ of integral $I_* = \int R^2\,\dd V_g$ ($\dd V_g = \sqrt{g}\,\dd^4 x$), let $P_h R$ be the $L^2(\dd V_h)$ projection onto $W_h$ and define the dual load residual
\begin{equation}\label{eq:residualnorm}
\rho_h(R) = \sup_{0\ne v_h\in W_h} \frac{\left|2\sum_f \delta_f \int_f v_h\,\dd A - \int_{\mathcal{K}_h} R v_h\,\dd V_h\right|}{\|v_h\|_{L^2(\dd V_h)}}.
\end{equation}
Because $R_h^{\mathrm{lift}} - P_h R$ is the $L^2(\dd V_h)$ Riesz representative of the numerator and is orthogonal to the finite-element projection error $P_h R - R$, separating the volume-measure discrepancy $\Delta_V(R) = \bigl|\int R^2(\dd V_h - \dd V_g)\bigr|$ gives the error bound
\begin{align}\label{eq:conditional}
\left|\Ccal_h^{\mathrm{lift}} - I_*\right| &\le \bigl(\|R_h^{\mathrm{lift}}\|_{L^2(\dd V_h)} + \|R\|_{L^2(\dd V_h)}\bigr) \nonumber\\
&\quad \times \sqrt{\rho_h(R)^2 + \|P_h R - R\|_{L^2(\dd V_h)}^2} + \Delta_V(R).
\end{align}
Existing $H^{-2}$ finite-element error estimates for polynomial Regge metrics ($p \ge 1$) do not automatically control $\rho_h(R)$ for piecewise-flat ($p=0$) edge lengths~\cite{GawlikNeunteufel2025,GawlikNeunteufel2026}, so both $\rho_h(R)$ and $\Delta_V(R)$ must be monitored directly. Moreover, for any nodal reference vector $c \in \mathbb{R}^{N_v}$ with load defect $e_b = b - M c$, the exact signed energy-error budget reads
\begin{equation}\label{eq:signedbudget}
b^T M^{-1} b - I_* = 2 c^T e_b + e_b^T M^{-1} e_b + (c^T M c - I_*),
\end{equation}
where the last term combines nodal interpolation and volume-measure errors. Because $2 c^T e_b$ and $c^T M c - I_*$ can carry opposite signs and cancel the positive defect $e_b^T M^{-1} e_b$, small net integral discrepancies can hide large local and variational errors. The differentiated derivative-error budget and an explicit Newton--Kantorovich stability certificate are given in \ref{app:errorbudget}.

\section{Periodic four-torus perturbations, tensor sectors, and Fourier spectrum}
\label{sec:torus}

\subsection{Warped four-torus reconstruction, edge sampling, and error cancellation}
\label{sec:torustest}

To benchmark curved, non-symmetric triangulations, we discretize the periodic four-torus $\mathbb{T}^4$ with $n^4$ vertices by subdividing each four-cube into 24 Freudenthal (Kuhn) four-simplices ($24n^4$ simplices total) and applying the smooth non-affine periodic warp
\begin{align}\label{eq:warp}
X_1 &= x_1 + w\sin(2\pi x_2), & X_2 &= x_2 + 0.7w\sin(2\pi x_3), \nonumber\\
X_3 &= x_3 + 0.9w\sin(2\pi x_4), & X_4 &= x_4 + 0.6w\sin(2\pi x_1).
\end{align}
We equip $\mathbb{T}^4$ with the conformally flat metric
\begin{equation}\label{eq:conformal}
g_{ab}(X) = e^{2u(X)}\delta_{ab}, \qquad u(X) = \varepsilon\sum_{j=1}^4 \alpha_j \cos(2\pi X_j),
\end{equation}
with $\alpha = (1, 0.7, 0.6, 0.8)$. In baseline runs each edge takes the midpoint proper length $\ell_{ij} = e^{u((X_i+X_j)/2)}|X_i - X_j|$ on locally unwrapped periodic images, with intrinsic Gram-matrix geometry (Supplemental Sec.~S1). Its exact scalar curvature is $R(g) = -6e^{-2u}(\Delta u + |\nabla u|^2)$, whose continuum $R^2$ integral is independent of $n$ and $w$:
\begin{align}\label{eq:analyticR2}
I_* &= \int_{\mathbb{T}^4}\sqrt{g}\,R(g)^2\,\dd^4 X \nonumber\\
&= 36(2\pi)^4\left[\frac{\varepsilon^2}{2}\sum_j \alpha_j^2 + \varepsilon^4\left(\frac{3}{8}\sum_j \alpha_j^4 + \frac{1}{2}\sum_{i<j} \alpha_i^2 \alpha_j^2\right)\right].
\end{align}

\begin{figure*}[!tb]
\centering
\includegraphics[width=0.84\textwidth]{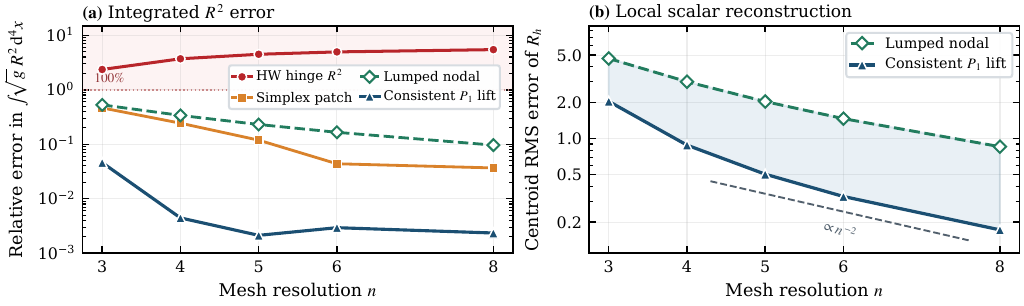}
\caption{Curvature-square and local scalar reconstruction on the warped periodic four-torus ($w=0.020$, $\varepsilon=0.030$, $n \in \{3,4,5,6,8\}$). (a) Relative error in $\int \sqrt{g} R^2\,\dd^4 x$ against Eq.~\eqref{eq:analyticR2} for barycentric hinge square, ten-hinge simplex patch, lumped nodal, and consistent $P_1$ lift. (b) Volume-weighted centroid RMS error of $R_h$ for consistent lift ($2.0500 \to 0.1723$) and lumped comparator ($4.6843 \to 0.8557$).}
\label{fig:R2refine}
\end{figure*}

Figure~\ref{fig:R2refine} compares $\Ccal_h^{\mathrm{HW}}$, the ten-hinge simplex patch average $\Ccal_h^{\mathrm{patch}}$, $\Ccal_h^{\mathrm{lump}}$, and $\Ccal_h^{\mathrm{lift}}$ at $w=0.020, \varepsilon=0.030$ (simplex volume ratio $2.03$ at $n=8$). Throughout, our benchmarks focus on barycentric-volume and $P_1$ nodal discretizations on distorted simplices, deferring direct circumcentric/Voronoi dual-cell $R^2$ comparisons~\cite{McDonaldMiller2008,GentleEtAl2009} to future work. Since~\eqref{eq:conformal} is conformally flat ($C_{\mu\nu\rho\sigma}=0$), the $546.6\%$ ($w=0.020$) and $916.2\%$ ($w=0.055$) discrepancy of $\Ccal_h^{\mathrm{HW}}$ at $n=8$ reflects traceless Ricci sectional curvature and barycentric volume anisotropy converging to a finite wrong limit rather than diverging. Consistent lifting sharply outperforms mass lumping: at $n=8$, $\Ccal_h^{\mathrm{lift}}$ reaches $0.234\%$ ($w=0.020$) and $1.409\%$ ($w=0.055$) integral error (centroid RMS $0.1723, 0.3199$), versus $9.631\%, 8.923\%$ (RMS $0.8557, 0.8500$) for $\Ccal_h^{\mathrm{lump}}$ due to $O(h^2)$ lumping damping.

To isolate edge-sampling sensitivity (Eliezer's non-metric $O(h^2)$ midpoint effect~\cite{Eliezer1989}), replacing midpoint lengths by three-point Gauss--Legendre proper-length integrals shifts $\Ccal_h^{\mathrm{HW}}$ at $w=0.055, n=8$ from $916.2\%$ to $830.9\%$---an $\sim 85\%$ $O(1)$ offset---while lifting ($1.409\% \to 1.648\%$) and lumping ($8.923\% \to 8.743\%$) remain stable (Supplemental Sec.~S2.2).

\begin{figure*}[!tb]
\centering
\includegraphics[width=0.84\textwidth]{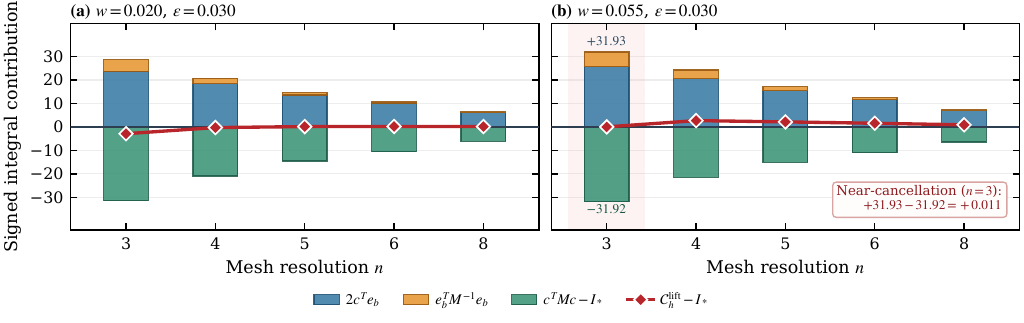}
\caption{Exact signed $R^2$ energy-error decomposition~\eqref{eq:signedbudget} on two warped four-torus mesh families ($\varepsilon=0.030$, $n \in \{3,4,5,6,8\}$). Small net integral errors (red) arise from near-cancellation between positive cross/defect terms ($2c^T e_b$, $e_b^T M^{-1} e_b$) and the negative reference term ($c^T M c - I_*$).}
\label{fig:budget}
\end{figure*}

Although the local RMS error of $R_h^{\mathrm{lift}}$ decreases monotonically in Fig.~\ref{fig:R2refine}(b), its integrated error varies nonmonotonically beyond $n=5$. Setting $c_i = R(g)(X_i)$ in Eq.~\eqref{eq:signedbudget} explains why (Fig.~\ref{fig:budget}): positive cross/defect terms cancel the negative interpolation/volume term $c^T M c - I_*$. At $(w,\varepsilon,n)=(0.055,0.030,3)$, $+25.599$, $+6.336$, and $-31.924$ cancel to $+0.01081$, yet a single-edge derivative equals $37.588241$ (centered-difference agreement $3.6\times 10^{-6}$; Supplemental Sec.~S2). Integrated $R^2$ accuracy alone is therefore unreliable as a variational diagnostic.

\subsection{Fixed-coupling conformal curvature Hessians}
\label{sec:fixedcoupling}

To probe the second variation of the fixed-coupling $R^2$ operator directly, consider the four-parameter conformal family $u(X) = \sum_{i=1}^4 a_i \cos(2\pi X_i)$ on $\mathbb{T}^4$. The exact curvature-square integral and Hessian $H_* = \nabla_a^2 I(a)$ are
\begin{align}
I(a)/K &= \tfrac{1}{2}\sum_i a_i^2 + \tfrac{3}{8}\sum_i a_i^4 + \tfrac{1}{2}\sum_{i<j} a_i^2 a_j^2, \nonumber\\
H_*/K &= (1 + |a|^2)I_4 + \tfrac{3}{2}\operatorname{diag}(a_i^2) + 2a a^T,
\label{eq:fixedhess}
\end{align}
with $K = 36(2\pi)^4$. Evaluating $H_{m,n} = \nabla_a^2 \Ccal_{m,n}$ at $a = 0.03(1,0.7,0.6,0.8)^T$ via centered differences of analytic geometric gradients (steps $2\times 10^{-5}$ and $10^{-5}$, independent of $\lambda$), we measure the relative Frobenius errors
\begin{equation}\label{eq:fixederrors}
e_{m,n} = \frac{\|H_{m,n} - H_*\|_F}{\|H_*\|_F}, \qquad m \in \{\mathrm{lift}, \mathrm{lump}, \mathrm{HW}\}.
\end{equation}
Figure~\ref{fig:fixedcoupling} (with full numerical values tabulated in Supplemental Table~S4) demonstrates that consistent $P_1$ lifting reproduces the continuum Hessian to $0.51\%$ ($w=0.020$) and $1.55\%$ ($w=0.055$) at $n=8$ ($98{,}304$ simplices). Strictly local mass lumping converges monotonically at $O(h^2)$ but remains six to nineteen times less accurate ($9.55\%$ and $8.98\%$ at $n=8$), whereas barycentric $\Ccal_h^{\mathrm{HW}}$ approaches a finite non-$R^2$ limit with $547\%$ and $915\%$ discrepancies. Using Gauss--Legendre segment lengths at $n=6$ reduces the HW Hessian error only from $827.4\%$ to $757.6\%$ at $w=0.055$, leaving the consistent lift at $3.14\%$.

\begin{figure*}[!tb]
\centering
\includegraphics[width=0.84\textwidth]{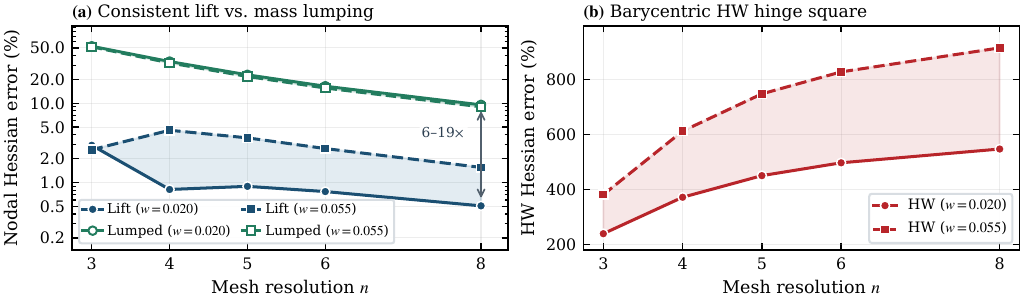}
\caption{Fixed-coupling curvature-square Hessian errors in the four-mode conformal chart against Eq.~\eqref{eq:fixedhess} ($n \in \{3,4,5,6,8\}$): (a) consistent $P_1$ lift versus strictly local mass-lumped comparator, and (b) barycentric Hamber--Williams hinge-square comparator.}
\label{fig:fixedcoupling}
\end{figure*}

\subsection{Flat tensor perturbations: gauge, TT, oblique modes, and mass-lumping trade-off}
\label{sec:tensorlinear}

Conformal perturbations cannot distinguish scalar modes from coordinate diffeomorphisms and transverse-traceless (TT) tensor modes. We therefore examine linearized metric perturbations $g_{ij} = \delta_{ij} + \sum_{m=1}^4 a_m A^{(m)}_{ij}\cos(2\pi k_m\cdot x)$ around flat $\mathbb{T}^4$, where the linearized scalar curvature is $\delta R = \partial_i\partial_j \delta g_{ij} - \Delta\operatorname{tr}\delta g$ and the continuum Hessian entries equal $2\int \delta_m R\,\delta_l R\,\dd^4 x$. Choosing four representative modes $(k_m, A^{(m)})$---an axial conformal mode $(e_1, 2I)$, an infinitesimal coordinate diffeomorphism $(e_1, 2e_1 e_1^T)$, a TT tensor mode $(e_1, 2\operatorname{diag}(0,1,-1,0))$, and an oblique nonconformal scalar mode $(e_1+e_2, 2e_3 e_3^T)$---yields the exact diagonal Hessian
\begin{equation}\label{eq:tensorstar}
H_* = (2\pi)^4 \operatorname{diag}(36, 0, 0, 16).
\end{equation}
For an edge with displacement $\Delta x_e$ and midpoint $x_e$, the exact first-order geodesic squared-length tangent is
\begin{equation}\label{eq:geodtangent}
\partial_m \ell_e^2 = \Delta x_e^T A^{(m)} \Delta x_e\,\cos(2\pi k_m\cdot x_e)\operatorname{sinc}(\pi k_m\cdot \Delta x_e),
\end{equation}
with $\operatorname{sinc} z = \sin z / z$; the coordinate mode is an exact vertex-displacement tangent. Writing $D_{fm} = \partial_m \mu_f$ and using $M = T_c^T W T_c$, Eqs.~\eqref{eq:hess-flat} and~\eqref{eq:liftflat} give
\begin{align}\label{eq:tensorhess}
H_{\mathrm{HW}} &= 2 D^T W^{-1} D, \qquad H_{\mathrm{lift}} = 2 (T_c^T D)^T M^{-1} (T_c^T D), \nonumber\\
H_{\mathrm{lump}} &= 2 (T_c^T D)^T M_L^{-1} (T_c^T D),
\end{align}
ordered as $H_{\mathrm{lump}} \preceq H_{\mathrm{lift}} \preceq H_{\mathrm{HW}}$. Because any exact vertex-displacement tangent generates a smooth family of flat embedded triangulations, it satisfies $D = 0$ identically; all three Hessians annihilate exact vertex-displacement gauge directions (numerically $< 4\times 10^{-28}$ across all meshes, with flat deficits $< 9\times 10^{-15}$). Alongside these three actions, we also test two volume-conserving area-weighted hinge allocations $\Vcal_f^{(p)} \propto A_f^p$ within each simplex ($p=1,2$, labeled ``Area'' and ``Area$^2$'').

\begin{table}[!tb]
\centering
\caption{Flat-background tensor perturbation benchmark on warped periodic four-tori. Multi-resolution convergence ($n=4,6,8$) is shown for consistent lift and mass-lumped comparators, together with direct hinge-squaring prescriptions at $n=8$. Here $E = \|H - H_*\|_F / \|H_*\|_F$, $\rho_1$ and $\rho_4$ normalize the axial-conformal and oblique diagonals by their exact continuum values, and $\rho_{\mathrm{TT}} = H_{33}/\|H_*\|_F$ measures spurious TT response.}
\label{tab:tensorlinear}
\setlength{\tabcolsep}{3.1pt}
\footnotesize
\begin{tabular}{rrcrrrr}
\toprule
$w$ & $n$ & Model & $E$ & $\rho_1$ & $\rho_{\mathrm{TT}}$ & $\rho_4$ \\
\midrule
0.020 & 4 & Lift   & 0.4191 & 0.995 & $7.22\times 10^{-4}$ & 2.013 \\
      & 6 & Lift   & 0.1883 & 1.002 & $1.46\times 10^{-4}$ & 1.456 \\
      & 8 & Lift   & 0.0994 & 1.002 & $4.43\times 10^{-5}$ & 1.241 \\
      & 4 & Lumped & 0.3381 & 0.660 & $2.86\times 10^{-4}$ & 0.671 \\
      & 6 & Lumped & 0.1651 & 0.834 & $9.08\times 10^{-5}$ & 0.843 \\
      & 8 & Lumped & 0.0961 & 0.903 & $3.38\times 10^{-5}$ & 0.910 \\
      & 8 & HW     & 19.81  & 6.465 & 3.910 & 46.99 \\
      & 8 & Area   & 23.85  & 9.004 & 5.441 & 55.03 \\
      & 8 & Area$^2$ & 31.61 & 13.274 & 8.018 & 70.76 \\
\midrule
0.055 & 4 & Lift   & 0.5913 & 1.067 & $6.23\times 10^{-3}$ & 2.303 \\
      & 6 & Lift   & 0.3025 & 1.035 & $1.67\times 10^{-3}$ & 1.677 \\
      & 8 & Lift   & 0.1561 & 1.019 & $5.17\times 10^{-4}$ & 1.350 \\
      & 4 & Lumped & 0.3068 & 0.685 & $2.40\times 10^{-3}$ & 0.772 \\
      & 6 & Lumped & 0.1457 & 0.849 & $9.15\times 10^{-4}$ & 0.926 \\
      & 8 & Lumped & 0.0842 & 0.913 & $3.57\times 10^{-4}$ & 0.966 \\
      & 8 & HW     & 32.74  & 10.266 & 5.988 & 74.73 \\
      & 8 & Area   & 36.57  & 13.187 & 7.618 & 81.94 \\
      & 8 & Area$^2$ & 45.99 & 18.452 & 10.594 & 100.77 \\
\bottomrule
\end{tabular}
\end{table}

Table~\ref{tab:tensorlinear} reveals two mechanisms. First, every direct hinge-squaring prescription (HW, Area, Area$^2$) produces severe spurious TT response ($\rho_{\mathrm{TT}} = 3.91\text{--}10.59$ at $n=8$): although a continuum TT wave has $\delta R = 0$, it carries nonzero Weyl sectional curvatures on individual triangles, so hinge-by-hinge squaring injects Weyl-squared and mesh-anisotropy terms. Tracing deficits over each vertex star before squaring---via consistent lifting or mass lumping---suppresses $\rho_{\mathrm{TT}}$ by four to five orders of magnitude. Crucially, this obstruction is structural rather than specific to barycentric weights: replacing barycentric hinge volumes by circumcentric/Voronoi hinge duals can reduce mesh anisotropy, but any hinge-by-hinge squaring prescription still squares individual sectional deficits and therefore cannot eliminate $O(1)$ Weyl contamination on TT perturbations. Suppressing $\rho_{\mathrm{TT}}$ requires tracing deficits over vertex stars before squaring, as in the vertex-dual Voronoi scalar-curvature constructions of Refs.~\cite{McDonaldMiller2008,GentleEtAl2009} (the orthogonal-dual counterpart of $\Ccal_h^{\mathrm{lump}}$) or the consistent $P_1$ lift $\Ccal_h^{\mathrm{lift}}$.

Second, Table~\ref{tab:tensorlinear} explains why lumping has a smaller total Frobenius error at $n=8$ ($0.0842$ vs $0.1561$ at $w=0.055$). On the axial mode $\rho_1$, lifting reaches $0.2\%$ ($w=0.020$) and $1.9\%$ ($w=0.055$) accuracy, whereas lumping shows an $O(h^2)$ downward bias ($\rho_1 = 0.660 \to 0.903$, matching $(2+\cos(\pi/4))/3 = 0.9024$), $5\text{--}50\times$ less accurate. On the shorter-wavelength oblique mode ($|k_4|^2 = 2$), lifting approaches unity from above ($\rho_4 = 2.013 \to 1.241$ at $w=0.020$), so the downward damping of $H_{\mathrm{lump}} \preceq H_{\mathrm{lift}}$ accidentally cancels most of that upward load overshoot at finite $n$.

Splitting the linearized lifted operator $L_h : X \to W_h$ relative to the continuum operator $L : X \to L^2$ via $P_h$ into the dual load residual $\rho_h = \|L_h - P_h L\|$ and projection error $p_h = \|(1-P_h)L\|$ gives the spectral error bound
\begin{equation}\label{eq:operatorbound}
\|H_h - H_*\| \le 2(\|L_h\| + \|L\|)\sqrt{\rho_h^2 + p_h^2}.
\end{equation}
Direct simplex quadrature at $n=8$ ($w=0.020, 0.055$) gives normalized residuals $\rho_h/\|L\| = 0.0863, 0.1586$ and projection errors $p_h/\|L\| = 0.0542, 0.0592$, consistent with the observed relative spectral errors $0.1087, 0.1707$ and upper bounds $0.2038, 0.3403$ from Eq.~\eqref{eq:operatorbound}. On the oblique mode, the dual load residual ($0.128, 0.228$) dominates the finite-element projection error ($0.081, 0.088$), confirming that discrete curvature-load accuracy is the primary bottleneck.

\subsection{Independent-edge Fourier spectrum, axial projection, and Kuhn Nyquist aliasing}
\label{sec:edgesymbol}

To inspect the full independent-edge perturbation spectrum, consider the unwarped periodic Kuhn triangulation at spacing $h = 1/n$~\cite{RocekWilliams1984}, where each vertex initiates 15 forward edge types $\xi \in \{0,1\}^4 \setminus \{0\}$. Writing the fractional squared-length perturbation as $u_\xi e^{i\theta\cdot j}$ at site $j$ and normalizing per unit cell (by four-dimensional scaling $M \propto h^4, b \propto h^2$, per-cell Hessian blocks are independent of $h$, while full-torus Hessians carry an overall factor $n^4 = h^{-4}$), Fourier transformation produces a scalar nodal load row $b(\theta)$, a positive mass symbol $m(\theta)$, and a $50\times 15$ hinge-load symbol $D(\theta)$ with Hermitian blocks
\begin{equation}\label{eq:edgesymbol}
\widehat{H}_{\mathrm{lift}}(\theta) = \frac{2 b(\theta)^\dagger b(\theta)}{m(\theta)}, \qquad
\widehat{H}_{\mathrm{HW}}(\theta) = 2 D(\theta)^\dagger W^{-1} D(\theta).
\end{equation}
Because $b(\theta)$ is a single row, $\widehat{H}_{\mathrm{lift}}$ has rank at most $1$ per momentum block and vanishes at $\theta = 0$ by flatness and the Schl\"afli identity. Scanning all $n^4$ blocks for $n = 4, 6, 8$ gives ranks $(1,11)$ for $(\widehat{H}_{\mathrm{lift}}, \widehat{H}_{\mathrm{HW}})$ at every $\theta \ne 0$ and $(0,5)$ at $\theta = 0$, while all four vertex-displacement gauge columns $G_{\xi\alpha}(\theta) = 2(e^{i\theta\cdot \xi}-1)\xi_\alpha/|\xi|^2$ lie in the nullspace at every nonzero momentum (Supplemental Sec.~S3). The ten remaining null directions of $\widehat{H}_{\mathrm{lift}}$ per block therefore represent non-scalar (Weyl and shear) edge deformations rather than gauge modes.

For an axial wave vector $\theta e_1$, exact Gram differentiation gives $m(\theta) = (2 + \cos\theta)/3$ and $b_\xi(\theta) = 2 - 2\cos\theta$ for the three transverse coordinate edges (zero otherwise). On a conformal plane wave with exact segment-integral edge tangents, the lift-to-continuum Hessian ratio achieves fourth-order accuracy:
\begin{equation}\label{eq:axialratio}
\mathcal{Q}(\theta) = \frac{[2\sin(\theta/2)/\theta]^4}{(2+\cos\theta)/3} = 1 - \frac{\theta^4}{720} + O(\theta^6),
\end{equation}
whereas row-sum mass lumping sets $m(\theta) \to 1$ and degrades Eq.~\eqref{eq:axialratio} to second order, $1 - \theta^2/6 + O(\theta^4)$.

This exact axial projection extends to arbitrary smooth axial symmetric tensor perturbations $A(x_1) = \delta g(x_1)$ on periodic four-tori partitioned into nonuniform axial slabs $I_j$ of arbitrary widths $\ell_j > 0$ with uniform transverse spacing $h_\perp$ (unit transverse volume, 24 Kuhn simplices per cell). Writing the transverse trace $s(x_1) = \sum_{i=2}^4 A_{ii}(x_1)$ and continuum linearized scalar curvature $Ls = -s''$, exact symbolic slab assembly (proved in Supplemental Sec.~S3.2) yields the layer-$j$ nodal curvature load
\begin{equation}\label{eq:slabload}
b_j = h_\perp^3 \left(\frac{s_j - s_{j-1}}{\ell_{j-1}} + \frac{s_j - s_{j+1}}{\ell_j}\right),
\end{equation}
which matches the continuous hat-function load of $-s''$ identically. Thus $L_h A = P_h L s$ holds exactly, every perturbation with $s = 0$ is a lift null mode, and the energy discrepancy satisfies the fourth-order bound
\begin{align}\label{eq:axialprojectionbound}
0 \le H_*[A,A] - H_h[A,A] &= 2\|(1 - P_h) L s\|_{L^2}^2 \nonumber\\
&\le \frac{2}{\pi^4}\sum_j \ell_j^4 \int_{I_j} |s^{(4)}|^2\,\dd x_1.
\end{align}
Full-grid assemblies across nine graded-mesh tests (layer-width ratios up to $4.01$) verify Eq.~\eqref{eq:slabload} to $1.44\times 10^{-14}$ (Supplemental Sec.~S3). Nonlayered warping breaks transverse translation symmetry and introduces a load defect ($0.0894$ at $n=6, w=0.055$), while exact vertex-displacement gauge nulls persist.

At the lattice ultraviolet cutoff (the Nyquist momentum $\theta = \pi e_1$ for even $n$), however, the one-sided Kuhn triangulation exhibits an exact gauge-aliasing obstruction to uniform operator-norm convergence. For the real cosine and sine conformal tangents $2I\cos(\pi x_1/h)$ and $2I\sin(\pi x_1/h)$, the edge coefficients are $u_\xi^c = 2$ ($\xi_1=0$) and $u_\xi^s = 4/\pi$ ($\xi_1=1$), with all other entries zero. Whereas each continuum Hessian equals $36\pi^4$ per cell ($36\pi^4 h^{-4}$ on the full torus), the per-cell lift Hessians are $3456$ and $0$ (giving a paired ratio $48/\pi^4$). The sine mode vanishes because it coincides identically with a discrete vertex-displacement gauge tangent:
\begin{equation}\label{eq:nyquistalias}
u^s = G(\pi e_1)\bigl(-\mathbf{1}_4/\pi\bigr), \qquad \mathbf{1}_4 = (1,1,1,1)^T.
\end{equation}
Any discrete curvature-square Hessian respecting discrete flat-embedding invariance is therefore forced to annihilate this Nyquist sine mode. Rescaling it by $h^2$ produces an $H^2$-bounded sequence with vanishing discrete curvature and $O(1)$ continuum $R^2$ norm. Crucially, Eq.~\eqref{eq:nyquistalias} stems from the one-sided chirality of Kuhn diagonals ($\xi \in \{0,1\}^4\setminus\{0\}$): adding reflected diagonals such as $(1,-1,0,0)$ breaks the exact alias (leaving a minimum relative distance $0.305$ to $\operatorname{ran} G(\pi e_1)$), and fixed-wavenumber smooth modes ($kh \to 0$) remain unaffected.

\section{Inert subdivision obstruction and transverse regularization}
\label{sec:subdivision}

A complementary test probes geometrically inert subdivisions, which refine the triangulation while keeping the piecewise-flat metric and hinge deficits fixed~\cite{BahrDittrichBroken2009,BahrDittrichImproved2009}. Splitting each four-simplex of a closed Euclidean complex $\mathcal{K}$ at its barycenter into five equal-volume flat subsimplices preserves total volume and integrated curvature, but each original curved hinge now lies in only two of the five child simplices per parent, shrinking its barycentric volume by $2/5$ while new interior hinges remain flat:
\begin{equation}\label{eq:15identity}
\Ccal_{\mathrm{HW}}[\mathcal{K}'] = \frac{5}{2}\,\Ccal_{\mathrm{HW}}[\mathcal{K}].
\end{equation}
On the regular five-simplex boundary, both $\Ccal_{\mathrm{HW}}$ and $\Ccal_{\mathrm{lift}}$ jump by $5/2$, from $11642.1839$ to $29105.4597$. Retaining the coarse $P_1$ space $W_0$ inside the fine space $W_1$ through a fixed combinatorial prolongation $P : W_0 \to W_1$ gives $P^T M_1 P = M_0$ and $P^T b_1 = b_0$ on inert refinements, so the coarse-blocked functional
\begin{equation}\label{eq:macroinvariance}
\Ccal_{\mathrm{block}}[\mathcal{K}'|\mathcal{K}] = (P^T b_1)^T (P^T M_1 P)^{-1} (P^T b_1) = \Ccal_{\mathrm{lift}}[\mathcal{K}]
\end{equation}
is strictly invariant under inert subdivision. Under non-inert edge variations at fixed prolongation weights $P$, the difference between the fine and coarse-blocked functionals remains nonnegative ($\Delta\Ccal = \Delta r^T M_1 \Delta r \ge 0$, where $\Delta r$ is the $M_1$-orthogonal fine-space residual), cleanly separating fine-scale and blocked edge forces.

Resolving a fixed singular Regge geometry with ever finer nested $P_1$ spaces $W_0 \subset W_1 \subset \cdots$ exposes a codimension-two divergence completely distinct from refining smooth-manifold approximations~\cite{Christiansen2024,GawlikNeunteufel2025}. Because the coarse lift $r_0 \in W_0$ and fine lift $r_1 \in W_1$ satisfy $(r_1 - r_0, v)_{L^2} = 0$ for all $v \in W_0$, every inert refinement increases the lifted functional monotonically by
\begin{equation}\label{eq:multilevelgap}
\Ccal_1 - \Ccal_0 = \|r_1 - r_0\|_{L^2(\dd V_h)}^2 \ge 0.
\end{equation}
As derived in \ref{app:proj_subdiv}, for any nested shape-regular, quasi-uniform inert refinement resolving nonzero hinge deficits with mesh diameter $h \to 0$, the lifted curvature-square functional diverges at the universal codimension-two rate
\begin{equation}\label{eq:codimscale}
\Ccal_h^{\mathrm{lift}} = \Theta(h^{-2}).
\end{equation}

This $h^{-2}$ blow-up is the exact simplicial analogue of continuum conical-singularity regularization~\cite{FursaevSolodukhin1995}. Modeling an area-$A$ patch of an isolated hinge in local product coordinates $(x,y) \in U \times \mathbb{R}^2$ and smearing the transverse delta function with a unit-integral kernel $K \in L^1(\mathbb{R}^2)\cap L^2(\mathbb{R}^2)$ at physical length scale $\ell_{\mathrm{reg}} > 0$ yields $R_{K,\ell_{\mathrm{reg}}}(x,y) = 2\delta\ell_{\mathrm{reg}}^{-2} K(y/\ell_{\mathrm{reg}})$, with squared norm and variation
\begin{align}
\mathcal{I}_{K,\ell_{\mathrm{reg}}} &= \frac{4\delta^2 A}{\ell_{\mathrm{reg}}^2}\|K\|_{L^2(\mathbb{R}^2)}^2, \label{eq:profile-energy}\\
\dot{\mathcal{I}}_{K,\ell_{\mathrm{reg}}} &= \frac{4\|K\|_2^2}{\ell_{\mathrm{reg}}^2}\left(2\delta A\dot{\delta} + \delta^2\dot{A} - 2\delta^2 A\frac{\dot{\ell}_{\mathrm{reg}}}{\ell_{\mathrm{reg}}}\right). \label{eq:profile-variation}
\end{align}
Even fixing normalization and the transverse second moment leaves the prefactor $\|K\|_2^2$ scheme-dependent: a Gaussian kernel and an exponential kernel of identical second moment $2$ have squared $L^2$ norms $1/(4\pi)$ and $3/(8\pi)$, differing by a factor of $3/2$ in both action and edge force. Consistent higher-curvature simplicial theories on fixed singular complexes therefore require specifying a physical blocking or regularization scale independently of inert mesh refinement.

\section{Background degeneracy and coarse-grained stiffness on the refined four-sphere}
\label{sec:sphere}

\subsection{Symmetric background equality and residual Hessian}
\label{sec:symmetrycore}

Applying the 1-to-5 subdivision of Sec.~\ref{sec:subdivision} to the regular five-simplex boundary yields a closed four-sphere complex $\mathcal{K}'$ with 12 vertices, 30 four-simplices, 80 hinges, and 45 edges split into two orbits under the $S_6$ automorphism group: 15 outer (``old'') edges of length $\ell$ and 30 inner edges of length $\beta\ell$, admissible for $\beta > \sqrt{3/8}$. Because this triangulation carries large microscopic deficits, it serves as a controlled finite-dimensional symmetry laboratory for testing exact background degeneracy and coarse-grained Schur-complement response rather than a continuum $S^4$ limit. Restricting the action bracket $B_m = \sum_f \mu_f - 2\Lambda V + \lambda\Ccal_m$ ($m\in\{\mathrm{HW},\mathrm{lift},\mathrm{lump}\}$) to $(\ell,\beta)$ is an exact symmetry reduction.

On this entire two-orbit family, all 20 original hinges carry one curvature $\Rcal_o$ and all 60 inner hinges carry a second curvature $\Rcal_i$. Assigning nodal values $\Rcal_o$ to the six old vertices and $3\Rcal_i - 2\Rcal_o$ to the six interior vertices reproduces $\Rcal_o$ and $\Rcal_i$ exactly as triangle-centroid averages on every hinge. The residual~\eqref{eq:residual} therefore vanishes identically: $\Ccal_{\mathrm{lift}} = \Ccal_{\mathrm{HW}}$ and all 45 edge gradients coincide on every symmetric configuration. By contrast, because $\Rcal_o \ne \Rcal_i$, mass lumping satisfies $b^T M_L^{-1} b < b^T M^{-1} b$ even on the symmetric branch, breaking background equality with $\SHW$ and $\Slift$. Setting $\Lambda = 1$, pure Regge gravity ($\lambda=0$) has the exact closed-form right-angled stationary point $\beta = 1/\sqrt{2} \approx 0.707107$, $\ell = \sqrt{12\pi/\Lambda} \approx 6.139960$ (with $\delta_{\mathrm{old}} = 0$ and $\delta_{\mathrm{in}} = \pi/2$). At $\lambda = 10^{-4}$, $\Slift$ and $\SHW$ share the identical stationary geometry $(\ell,\beta) = (6.141958, 0.706877)$ (all 45 relative-length gradients $< 3\times 10^{-13}$), whereas $\Slump$ shifts to $(6.140292, 0.707068)$.

To quantify how $\SHW$ and $\Slift$ separate off the symmetry orbit, consider any smooth path $q(\varepsilon)$ passing at $\varepsilon = 0$ through an exactly representable configuration $\Rcal_0 \in \mathrm{ran}(T_c)$, with diagonal weight matrix $W_0$ and $W_0$-orthogonal projector $\Pi_0$ onto $\mathrm{ran}(T_c)$. Because $\Rcal_0$ lies in the range of $T_c$ for every positive weight, the linear term in Eq.~\eqref{eq:residual} vanishes and the curvature-square gap opens quadratically:
\begin{equation}\label{eq:quadraticdepart}
G(q(\varepsilon)) \equiv \Ccal_{\mathrm{HW}} - \Ccal_{\mathrm{lift}} = \varepsilon^2 \|(I-\Pi_0)\dot{\Rcal}_0\|_{W_0}^2 + O(\varepsilon^3).
\end{equation}
In relative edge coordinates $q = q_0 \odot (1+x)$ with Jacobian $J = \partial\Rcal/\partial x|_{x=0}$, the Hessian of this gap is
\begin{equation}\label{eq:gaphessian}
H_G = 2 J^T W_0 (I-\Pi_0) J \succeq 0.
\end{equation}
Decomposing the 45-edge, 80-hinge, and 12-vertex spaces into eigenspaces of the $S_6$ transposition class sum $C_X = \sum_{i<j} P^X_{(ij)}$~\cite{Sagan2001} gives the exact sector dimensions in Table~\ref{tab:classsum}. Equivariance and injectivity of $T_c$ map each edge sector into the quotient hinge sector orthogonal to $\mathrm{ran}(T_c)$, bounding the sector ranks by $0, 5, 18, 10$ (total rank $\le 33$, nullity $\ge 12$). Both invariant orbit directions ($\chi = 15$) and at least ten directions in the standard sector ($\chi = 9$) lie in $\ker H_G$. In \ref{app:rankcert}, an exact rational-arithmetic Neumann certificate at $\beta = 1$ combined with real analyticity proves that $\mathrm{rank}(H_G) = 33$ holds generically across the admissible two-orbit family (confirmed numerically across eight ratios $\beta \in [0.64, 1.5]$). Even along a non-orbit null direction $p \in \ker H_G$, finite deformations generally break representability at quartic order, with derivative-predicted coefficient $125.9307$ matching finite-amplitude sweeps to $6.2\times 10^{-5}$ (\ref{app:rankcert} and Supplemental Sec.~S4).

\begin{table}[!tb]
\centering
\caption{Exact dimensions of the $S_6$ transposition-sum eigenspaces ($\chi$) on the 45-edge refined four-sphere and positive eigenvalues of $H_G$ at $(\ell,\beta)=(6.141958,0.706877)$ in relative edge coordinates (multiplicities in parentheses).}
\label{tab:classsum}
\setlength{\tabcolsep}{3.8pt}
\footnotesize
\begin{tabular}{rrrrl}
\toprule
$\chi$ & Edge & Hinge & Vertex & Positive spectrum of $H_G$ \\
\midrule
15 & 2  & 2  & 2  & none \\
9  & 15 & 15 & 10 & $19232.59\ (5)$ \\
5  & 18 & 27 & 0  & $358.44,\ 19769.50\ (9,9)$ \\
3  & 10 & 20 & 0  & $436.95\ (10)$ \\
0  & 0  & 16 & 0  & --- \\
\bottomrule
\end{tabular}
\end{table}

\subsection{Full second variation and Schur-complement inner-edge elimination}
\label{sec:schur}

At any exactly represented common stationary configuration, the full gravitational Hessians of $B_{\mathrm{HW}}$ and $B_{\mathrm{lift}}$ obey
\begin{equation}\label{eq:fullhupdate}
H_{\mathrm{HW}} = H_{\mathrm{lift}} + \lambda H_G.
\end{equation}
For $\lambda \ge 0$, the min--max principle orders every eigenvalue of $H_{\mathrm{HW}}$ above that of $H_{\mathrm{lift}}$. Along the uniform scaling direction $\mathbf{1}_{45}$, Eq.~\eqref{eq:wardtrace} gives the negative directional second derivative $\mathbf{1}_{45}^T H_m \mathbf{1}_{45} = -16\Lambda V < 0$ for $\Lambda > 0$, producing a Euclidean conformal-factor mode that lies wholly inside the two-dimensional $S_6$-invariant block ($\chi=15 \subset \ker H_G$) and is unaffected by the gap update.

Partitioning the relative edge coordinates into prescribed outer variables $q_O$ (the 15 old edges) and relaxed inner variables $q_I$ (the 30 interior edges) mimics a simplicial coarse-graining step~\cite{DittrichSteinhaus2014}. Whenever the inner block $P \equiv H_{\mathrm{lift},II}$ is positive definite, eliminating $q_I$ defines a unique stationary inner branch $q_{I,m}(q_O)$ with linear response $L_m = -H_{m,II}^{-1} H_{m,IO}$ and reduced Schur-complement Hessian $\Hred_m = H_{m,OO} + H_{m,OI} L_m$. Factoring $H_G = D^T D$ with $D = \sqrt{2} W_0^{1/2}(I-\Pi_0)J = (D_O, D_I)$ and setting $F = D_O + D_I L_{\mathrm{lift}}$, exact quadratic minimization over the inner variables (derived in \ref{app:rankcert}) yields the inner-edge response shift and reduced stiffness excess
\begin{align}
L_{\mathrm{HW}} - L_{\mathrm{lift}} &= -\lambda H_{\mathrm{HW},II}^{-1}\bigl[(H_G)_{IO} + (H_G)_{II} L_{\mathrm{lift}}\bigr], \label{eq:innerupdate}\\
\Hred_{\mathrm{HW}} - \Hred_{\mathrm{lift}} &= \lambda F^T \bigl(I + \lambda D_I P^{-1} D_I^T\bigr)^{-1} F \succeq 0, \label{eq:reducedgap}
\end{align}
which obey the two-sided spectral bounds
\begin{equation}\label{eq:reducedbounds}
(\lambda/\gamma)\, F^T F \preceq \Hred_{\mathrm{HW}} - \Hred_{\mathrm{lift}} \preceq \lambda F^T F,
\end{equation}
with $\gamma = 1 + \lambda\|D_I\|_2^2 / \mu_{\min}(P)$.

\begin{figure*}[!tb]
\centering
\includegraphics[width=0.86\textwidth]{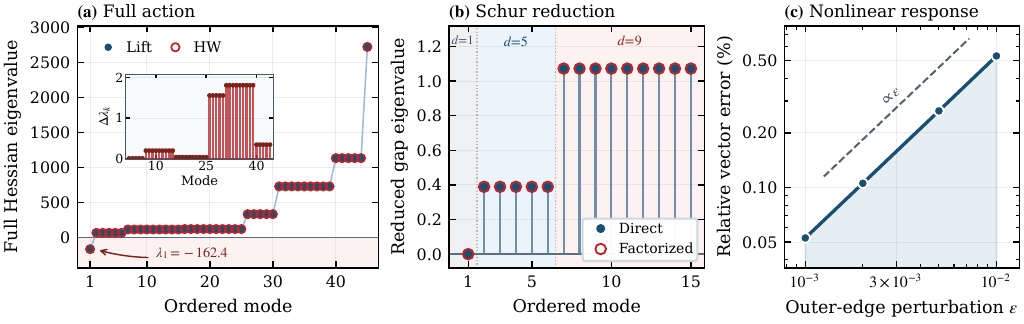}
\caption{Full and coarse-grained second-variation structure on the symmetric 45-edge stationary four-sphere ($\Lambda=1$, $\lambda=10^{-4}$). (a) Ordered lift and HW Hessian eigenvalues (unique negative scale mode $\lambda_1 = -162.4$); the inset shows the positive excess $\Delta\lambda_k = \lambda_{\mathrm{HW},k} - \lambda_{\mathrm{lift},k}$ across modes $2\text{--}44$. (b) Direct and factorized 15-edge reduced stiffness gap $\Hred_{\mathrm{HW}} - \Hred_{\mathrm{lift}}$ from Eq.~\eqref{eq:reducedgap}. (c) Relative error between the linear update~\eqref{eq:innerupdate} and nonlinear inner-edge solutions.}
\label{fig:stationaryresponse}
\end{figure*}

At $\Lambda = 1, \lambda = 10^{-4}$, both full 45-edge Hessians have inertia $(1,0,44)$: along $\mathbf{1}_{45}$, $\mathbf{1}_{45}^T H_m \mathbf{1}_{45} = -16\Lambda V = -7106.1269$ (Rayleigh quotient $-157.9139$), and mixing in the $S_6$-invariant block yields one negative eigenvalue $\lambda_1 = -162.3661$ (identical to $2.1\times 10^{-10}$) plus 44 positive eigenvalues in $[70.4145, 2718.6908]$ (lift) and $[70.4293, 2718.6908]$ (HW; verified by automatic differentiation to $3.4\times 10^{-10}$). Thus $\ker H_G$ contains no zero modes of $H_m$, and $P \succ 0$ ($\mu_{\min} = 123.9835$ for lift, $124.0272$ for HW). Under $S_6$, the 15 outer edges split into sectors of dimensions $1, 5, 9$: the scale mode lies in $\ker F$, while the $d=5,9$ shape sectors acquire reduced gap eigenvalues $0.389232$ and $1.072384$ ($\gamma = 1.005182$). Figure~\ref{fig:stationaryresponse} confirms Eq.~\eqref{eq:reducedgap} and shows nonlinear inner-edge solves tracking Eq.~\eqref{eq:innerupdate} across $\varepsilon \in [10^{-3}, 10^{-2}]$ (relative errors $0.053\%\text{--}0.532\%$); three asymmetric outer-edge constraints further agree within $0.06\%$ (action) and $0.15\%$ (reaction) at $\varepsilon = 10^{-3}$ (Supplemental Sec.~S4).

\subsection{Static shape susceptibility, mass lumping, and asymmetric finite deformations}
\label{sec:susceptibility}

To evaluate the physical impact of Eq.~\eqref{eq:reducedgap}, restrict the outer edges to the 14-dimensional mean-zero shape subspace $\mathcal{A}$ orthogonal to $\mathbf{1}_{15}$ (excluding the negative scale mode) with orthonormal basis $U_{\mathcal{A}} \in \mathbb{R}^{15\times 14}$. Coupling a weak generalized source $-j^T q_O$ ($j\in\mathcal{A}$) to the reduced action $\widehat{B}_m(q_O) = B_m(q_O,q_{I,m}(q_O))$ produces the linear response
\begin{align}\label{eq:shapechi}
q_{O,m}(j) &= (\Hred_{m,\mathcal{A}})^{-1} j + O(\|j\|^2), \nonumber\\
(\Hred_{\mathrm{HW},\mathcal{A}})^{-1} &\preceq (\Hred_{\mathrm{lift},\mathcal{A}})^{-1}.
\end{align}
Table~\ref{tab:susceptibility} tracks the symmetric stationary branches across five couplings $\lambda\Lambda \in [0, 3\times 10^{-2}]$ for all three actions. Because $\Hred_{m,\mathcal{A}}$ acts as a scalar $k_{m,d}$ on the $d=5$ and $d=9$ irreducible sectors, the relative susceptibility suppression $1 - k_{\mathrm{lift},d}/k_{\mathrm{HW},d}$ reaches $12.83\%$ ($d=5$) and $17.22\%$ ($d=9$) at $\lambda\Lambda = 0.03$. Full 44-equation nonlinear solves under identical finite sources $j = \varepsilon k_{\mathrm{lift},d} p$ confirm directional suppressions of $12.835\%$ and $17.206\%$ at $\varepsilon = 10^{-3}$, and $12.863\%$ and $17.068\%$ at $\varepsilon = 10^{-2}$ (residuals $< 6\times 10^{-13}$). Along its own symmetric stationary branch (shifted to $\ell = 6.21927$, $\beta = 0.698807$ at $\lambda\Lambda=0.03$), $\Slump$ produces strictly softer shape stiffnesses ($412.033$ and $927.752$), extending the ordering to $k_{\mathrm{lump},d} < k_{\mathrm{lift},d} < k_{\mathrm{HW},d}$.

\begin{table*}[!tb]
\centering
\caption{Reduced shape stiffnesses $k_{m,d}$ ($d=5,9$) on the symmetric stationary branches of the refined four-sphere for lumped, consistent lift, and HW actions, together with the linear susceptibility suppression $1 - k_{\mathrm{lift},d}/k_{\mathrm{HW},d}$ (in percent) between the two actions sharing identical backgrounds.}
\label{tab:susceptibility}
\setlength{\tabcolsep}{6.0pt}
\footnotesize
\begin{tabular}{rrrrrrrrr}
\toprule
$\lambda\Lambda$ & \multicolumn{3}{c}{$k_{m,5}$} & \multicolumn{3}{c}{$k_{m,9}$} & \multicolumn{2}{c}{Suppression (\%)} \\
\cmidrule(lr){2-4}\cmidrule(lr){5-7}\cmidrule(lr){8-9}
 & Lumped & Lift & HW & Lumped & Lift & HW & $d=5$ & $d=9$ \\
\midrule
0              & 310.792 & 310.792 & 310.792 &  691.359 &  691.359 &  691.359 &  0.000 &  0.000 \\
$10^{-4}$      & 311.140 & 311.600 & 311.989 &  692.169 &  693.451 &  694.523 &  0.125 &  0.154 \\
$10^{-3}$      & 314.274 & 318.737 & 322.500 &  699.451 &  711.988 &  722.527 &  1.167 &  1.459 \\
$10^{-2}$      & 345.222 & 378.576 & 408.196 &  771.529 &  870.900 &  962.834 &  7.256 &  9.548 \\
$3\times 10^{-2}$ & 412.033 & 472.915 & 542.530 & 927.752 & 1120.554 & 1353.693 & 12.832 & 17.222 \\
\bottomrule
\end{tabular}
\end{table*}

\begin{figure*}[!tb]
\centering
\includegraphics[width=0.84\textwidth]{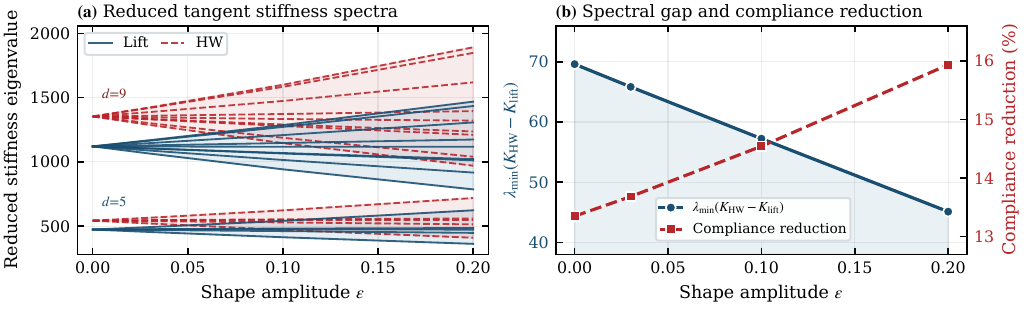}
\caption{Asymmetric finite-deformation stiffness spectra on the refined four-sphere at $\lambda\Lambda = 0.03$ (Table~\ref{tab:offstationary}). (a) Splitting of the 14 reduced tangent stiffness eigenvalues for lift and HW. (b) Minimum excess eigenvalue $\lambda_{\min}(K_{\mathrm{HW}} - K_{\mathrm{lift}}) > 0$ (left) and directional compliance reduction $1 - \chi_{\mathrm{HW}}/\chi_{\mathrm{lift}}$ (right).}
\label{fig:off_symmetry_spectra}
\end{figure*}

We also test whether the stiffness ordering between $\SHW$ and $\Slift$ persists away from exact representability under finite asymmetric outer-edge constraints $x_O = \varepsilon p$, where $p \in \mathcal{A}$ is a fixed generic unit mean-zero outer-edge vector (drawn deterministically from a fixed standard-normal seed, projected onto $\mathcal{A}$, and normalized to $\|p\|_2 = 1$; exact components archived in Supplemental Sec.~S4), causing the relaxed inner backgrounds to separate ($q_{I,\mathrm{HW}}(q_O) \ne q_{I,\mathrm{lift}}(q_O)$). Solving $\partial_{q_I} B_m = 0$ independently for each action at $\lambda\Lambda = 0.03$, we evaluate the 14-dimensional common-chart tangent stiffness and directional compliance
\begin{align}\label{eq:offstiff}
K_m(\varepsilon) &= U_{\mathcal{A}}^T \bigl(H_{OO} - H_{OI} H_{II}^{-1} H_{IO}\bigr)_m U_{\mathcal{A}}, \nonumber\\
\chi_m(\varepsilon) &= (U_{\mathcal{A}}^T p)^T K_m(\varepsilon)^{-1} (U_{\mathcal{A}}^T p).
\end{align}
As Table~\ref{tab:offstationary} and Fig.~\ref{fig:off_symmetry_spectra} show, although finite asymmetry lifts the five- and ninefold degeneracies, the stiffness excess remains strictly positive definite ($\lambda_{\min}(K_{\mathrm{HW}} - K_{\mathrm{lift}}) = 45.094$ at $\varepsilon = 0.20$), while directional compliance suppression grows from $13.35\%$ to $15.93\%$.

\begin{table*}[!tb]
\centering
\caption{Reduced 14-dimensional tangent stiffness spectra and directional compliance reduction $1 - \chi_{\mathrm{HW}}/\chi_{\mathrm{lift}}$ along a finite asymmetric outer-edge constraint path at $\lambda\Lambda = 0.03$ (free-gradient norms $< 1.1\times 10^{-10}$).}
\label{tab:offstationary}
\footnotesize
\begin{tabular}{rrrrrrr}
\toprule
$\varepsilon$ & $\min K_{\mathrm{lift}}$ & $\max K_{\mathrm{lift}}$ & $\min K_{\mathrm{HW}}$ & $\max K_{\mathrm{HW}}$ & $\lambda_{\min}(K_{\mathrm{HW}} - K_{\mathrm{lift}})$ & Reduction (\%) \\
\midrule
0    & 472.915 & 1120.554 & 542.530 & 1353.693 & 69.615 & 13.35 \\
0.03 & 453.906 & 1168.693 & 519.797 & 1423.971 & 65.839 & 13.69 \\
0.10 & 413.022 & 1285.753 & 470.792 & 1600.143 & 57.229 & 14.54 \\
0.20 & 361.551 & 1468.915 & 408.949 & 1892.259 & 45.094 & 15.93 \\
\bottomrule
\end{tabular}
\end{table*}

\section{Real Lorentzian geometries, mixed boundary action, and Starobinsky cosmology}
\label{sec:lorentzian}

\subsection{Lorentzian product bulk tests and finite HW limit}
\label{sec:lorentzproduct}

To evaluate curvature-square discretizations directly with signed Lorentzian squared intervals~\cite{Sorkin1975,Sorkin2019,AsanteDittrichPadua2021,JercherSteinhaus2024}, we require every four-simplex to have signature $(-,+,+,+)$ and non-null subfaces ($\det G_f \ne 0$). Using positive volume densities $V_\sigma = \sqrt{|\det G_\sigma|}/24$ and $A_f = \sqrt{|\det G_f|}/2$, and extending $W_{ff} = \sum_{\sigma\supset f} V_\sigma/10$ and $T_c$ over all triangles (with $\mu_f = 2A_f\delta_f$ on curved bulk hinges, $0$ on flat or boundary hinges, and $b = T_c^T \mu$), the algebraic identity $M = T_c^T W T_c$ persists:
\begin{equation}\label{eq:lorentzbulk}
\Ccal_{\mathrm{HW}} = \mu^T W^{-1} \mu, \qquad \Ccal_{\mathrm{lift}} = b^T (T_c^T W T_c)^{-1} b.
\end{equation}
For general Lorentzian four-simplices containing both timelike and spacelike hinges, interior dihedral angles are computed uniformly without branch ambiguity by Wick-rotated analytic continuation $\eta_\kappa = \operatorname{diag}(-1+i\kappa, 1, 1, 1)$ ($\kappa \to 0^+$) in the simplex Gram matrix $G_\kappa$~\cite{AsanteDittrichPadua2021}. Forming $H = B G_\kappa^{-1} B^T$ (where $B \in \mathbb{R}^{5\times 4}$ stacks $-\mathbf{1}_4^T$ atop $I_4$), the complex interior dihedral angle at the hinge opposite faces $i$ and $j$ is evaluated on the principal branch as $\vartheta_{ij} = \arccos[-H_{ij}/(\sqrt{H_{ii}}\sqrt{H_{jj}})]$. On a timelike bulk hinge ($\det G_f < 0$, Euclidean normal two-plane), $\operatorname{Im}\vartheta_{ij} = 0$ and the deficit is the real spatial rotation $\delta_f = 2\pi - \sum_{\sigma\supset f}\operatorname{Re}\vartheta_{\sigma f}$; on a spacelike hinge ($\det G_f > 0$, Lorentzian normal two-plane), the bulk boost deficit is $\delta_f = -\sum_{\sigma\supset f}\operatorname{Im}\vartheta_{\sigma f}$ and the exterior boundary boost angle is $\psi_f = -\sum_{\sigma\supset f}\operatorname{Im}\vartheta_{\sigma f}$, matching the continuum Gibbons--Hawking--York and Dyer--Hinterbichler signs consistently across simultaneously active rotation and boost hinges (Supplemental Sec.~S1.1).

As a static rotation-hinge test, consider $\Sigma_2 \times D_{1,1}$, where $\Sigma_2$ is the boundary of a tetrahedron of fixed area $A_\Sigma = \sqrt{3}$ and $D_{1,1} = [0,\tau_0]\times[0,L_0]$ ($\tau_0 = 0.83, L_0 = 1.17$) is a flat Minkowski rectangle with metric $-\dd t^2 + \dd z^2$. Subdividing each triangle product into six staircase paths yields 48 Lorentzian four-simplices with eight curved timelike hinges carrying pure spatial rotations. By Gauss--Bonnet on $\Sigma_2$, the bulk Einstein--cosmological bracket remains strictly constant under area-preserving edge deformations ($y \in \mathbb{R}^5$). At the equilateral base $y = 0$, $\Ccal_{\mathrm{lift}} = 858.557$ versus $\Ccal_{\mathrm{HW}} = 7082.932$ (and $832.843$ vs $7101.631$ at the distorted point $y = 0.08(1,-2,0.5,0.4,-0.7)^T$); although $\Ccal_{\mathrm{HW}} > \Ccal_{\mathrm{lift}}$, the Hessian of their difference is indefinite away from exact representability (minimum eigenvalue $-71.61$ at $y=0$; diagnostics in Supplemental Sec.~S5).

To introduce genuine spacelike boost deficits, consider the time-dependent Lorentzian strip metric
\begin{align}\label{eq:boostmetric}
\dd s^2 &= -\dd t^2 + a(t)^2\dd x^2 + \dd y^2 + \dd z^2, \nonumber\\
a(t) &= 1 + \varepsilon\sin^4(\pi t),
\end{align}
on $0 \le t \le 1$, periodic $x \in [0,1)$, and a flat transverse two-torus of area $A_\perp = 1.13 \times 1.27$. Its scalar curvature is $R = 2a''/a$, giving bulk $R^2$ integral $4A_\perp\int_0^1 (a'')^2/a\,\dd t$ and exact amplitude Hessian at $\varepsilon = 0$:
\begin{equation}\label{eq:timehess}
H_*^{\mathrm{time}} = 32\pi^4 A_\perp.
\end{equation}
Partitioning $x$ into $N_x$ edges and $t$ into $N_t$ slabs of proper step $\Delta t = 1/N_t$ with spatial edges $\ell_j = a(j\Delta t)/N_x$ produces isosceles Minkowski trapezoids of rapidity $2\eta_j$, where $\eta_j = \operatorname{arsinh}[(\ell_{j+1} - \ell_j)/(2\Delta t)]$. Gluing adjacent slabs concentrates signed boost deficits $\delta_f = 2(\eta_j - \eta_{j-1})$ on spacelike transverse triangles over interior vertices, while all other bulk deficits vanish. Across the joint refinement sequence $(N_t, N_x, N_y)$ ($N_z = N_y$), every four-simplex retains signature $(-,+,+,+)$ and nondegenerate subfaces. As Table~\ref{tab:lorentzjoint} (columns 3--4) shows, the lifted bulk Hessian error $E_{\mathrm{lift}}$ drops monotonically from $16.28\%$ to $1.22\%$ at $(16,9,9)$ ($279{,}936$ simplices), whereas the barycentric HW error climbs from $803\%$ to $1776\%$. Crucially, $\Ccal_{\mathrm{HW}}$ does not diverge on this smooth geometry; it approaches a finite wrong continuum limit. Each curved transverse triangle belongs to six simplices of volume $V_\sigma \approx \frac{1}{12}\Delta t (a/N_x) A_f$, giving barycentric volume $\Vcal_f = \frac{1}{20}\Delta t (a/N_x) A_f$ and exact asymptotic limit
\begin{equation}\label{eq:hwlimit20}
\Ccal_{\mathrm{HW}} \longrightarrow 20 \times 4A_\perp\int_0^1 \frac{(a'')^2}{a}\,\dd t \qquad (E_{\mathrm{HW}} \to 19.00).
\end{equation}
This factor $20 = 6 \times (10/3)$ separates cleanly into a factor of $6$ from squaring a single curved plane out of six orthogonal two-planes (Riemann-squared versus $R^2$) and a factor of $10/3$ from barycentric volume misallocation onto flat hinges.

\subsection{Dyer--Hinterbichler mixed boundary action and translation-invariant versus seam triangulations}
\label{sec:mixedboundary_main}

On a manifold with boundary, the Hartle--Sorkin Regge--York bracket $B_0 = 2\sum_{f\,\mathrm{bulk}} A_f\delta_f + 2\sum_{f\,\partial} A_f\psi_f - 2\Lambda V$~\cite{HartleSorkin1981} fixes the induced boundary metric, while $f(R)$ gravity requires an additional boundary term so metric variations remain well-posed without fixing normal derivatives~\cite{DyerHinterbichler2009,GuarnizoCastanedaTejeiro2010}. Splitting the nodal auxiliary scalar $z = (z_I, z_B)$ into interior ($I$) and prescribed boundary ($B$) nodes, with interior and boundary curvature loads
\begin{equation}\label{eq:bulkboundaryb}
b_i(q) = 2\sum_{f\,\mathrm{bulk}} \delta_f \int_f \varphi_i\,\dd A, \qquad
c_i(q) = 2\sum_{f\,\partial} \psi_f \int_f \varphi_i\,\dd A,
\end{equation}
where $\psi_f$ is the exterior boundary angle, the local mixed action bracket at fixed coupling $\lambda$ is
\begin{equation}\label{eq:mixedaction}
B_{\mathrm{mix}}(q,z) = B_0(q) + \lambda\bigl[2 z^T b(q) + 2 z^T c(q) - z^T M(q) z\bigr].
\end{equation}
Stationarity with respect to $z_I$ determines the interior scalar field
\begin{equation}\label{eq:mixsolve}
z_I = M_{II}^{-1}\bigl(b_I - M_{IB} z_B\bigr).
\end{equation}
Writing $r = M^{-1} b$ and the boundary Schur complement $\mathcal{S} = M_{BB} - M_{BI} M_{II}^{-1} M_{IB} \succ 0$, eliminating $z_I$ yields $B_{\mathrm{mix},D}(q) = B_0(q) + \lambda C_D(q)$ with
\begin{equation}\label{eq:mixschur}
C_D(q) = b^T M^{-1} b - (z_B - r_B)^T \mathcal{S} (z_B - r_B) + 2 z_B^T c_B,
\end{equation}
whose exact envelope variation at fixed boundary scalar data $z_B$ is
\begin{equation}\label{eq:mixgradient}
\dd C_D = 2 z^T \dd b + 2 z_B^T \dd c_B - z^T (\dd M) z.
\end{equation}
Replacing $M$ by the diagonal lumped matrix $M_L$ decouples $z_I = M_{L,II}^{-1} b_I$ from $z_B$ while retaining the same local boundary pairing $2 z_B^T c_B$.

For the strip metric~\eqref{eq:boostmetric} with outward timelike end normals, the continuum Dyer--Hinterbichler curvature-square bracket reads
\begin{equation}\label{eq:timeboundary}
C_D = 4A_\perp \int_0^1 \frac{(a'')^2}{a}\,\dd t - 4A_\perp [a' R]_0^1, \qquad R = \frac{2a''}{a},
\end{equation}
whose variation cancels the $\delta a'$ end terms identically at fixed $(a, R)|_\partial$. To test both fixed-data and boundary-data-changing perturbations simultaneously, set $a(t) = 1 + \sum_{m=1}^4 u_m f_m(t)$ with $f = (\sin\pi t, \sin 2\pi t, t(1-t), t(1-t)(2t-1))$: all four modes fix $a$ at $t=0,1$, while only the first two fix $R$. At $u=0$, the boundary-completed continuum Hessian is diagonal:
\begin{align}\label{eq:boundaryreference}
(H_D)_{ij} &= 8A_\perp\left\{\int_0^1 f_i'' f_j''\,\dd t - [f_i' f_j'' + f_j' f_i'']_0^1\right\}, \nonumber\\
H_D &= A_\perp \operatorname{diag}(4\pi^4, 64\pi^4, -32, -96),
\end{align}
with a vanishing off-diagonal $2\times 2$ mixed block from exact bulk--boundary cancellation.

On the flat strip-product mesh, let $D$ be the interior boost-load tangent, $B = T_c^T D$, and $Z$ the nodal auxiliary tangent solving Eq.~\eqref{eq:mixsolve} with prescribed $Z_{Bm} = 2 f_m''|_\partial$ (residual $< 1.1\times 10^{-15}$). Adding the end-cell boost slopes $s_m^{(0)}$ and $s_m^{(1)}$ (one-sided $\Delta t$ differences of $f_m$ at $t=0,1$) gives the discrete boundary-completed Hessian
\begin{equation}\label{eq:discHmix}
H_{D,h} = 2\bigl(Z^T B + B^T Z - Z^T M Z\bigr) - 8A_\perp\bigl[s_i f_j'' + s_j f_i''\bigr]_0^1.
\end{equation}
Here the triangulation ordering across periodic spatial boundaries plays an important structural role: preserving local cyclic cell coordinates produces a strictly translation-invariant periodic Kuhn mesh (TI-Kuhn, uniform dual vertex volumes), whereas sorting triangle vertices by global index flips simplex diagonals along the periodic wrap seam (Seam mesh, creating an intra-layer dual-volume ratio of $1.68\text{--}1.71$). Table~\ref{tab:lorentzjoint} compares both meshes for consistent and lumped mass matrices up to $N_t = 16$ ($279{,}936$ simplices). On the TI-Kuhn mesh, consistent lifting achieves fourth-order convergence with $E_D = 3\times 10^{-5}$ ($0.003\%$) and exact bulk--boundary mixed cancellation ($E_{\mathrm{mix}} = 0$ to machine precision), outperforming mass lumping ($E_D = 2.54\%$) by nearly three orders of magnitude. Even on the seam-broken mesh, consistent lifting ($E_D = 0.82\%$, $E_{\mathrm{mix}} = 0.59\%$) still improves on mass lumping ($E_D = 2.36\%$) by a factor of three, whereas the non-boundary-completed HW fixed-boundary $2\times 2$ block error against Eq.~\eqref{eq:boundaryreference} reaches $1849\%$ at $(16,9,9)$ (paralleling the $1776\%$ single-mode bulk error in Table~\ref{tab:lorentzjoint}).

\begin{table*}[!tb]
\centering
\caption{Joint refinement of the Lorentzian boost-hinge bulk (Sec.~\ref{sec:lorentzproduct}) and Dyer--Hinterbichler mixed-boundary (Sec.~\ref{sec:mixedboundary_main}) $R^2$ amplitude Hessians on $(N_t, N_x, N_y)$ strip-product grids ($N_z = N_y$). Bulk errors compare against Eq.~\eqref{eq:timehess}; mixed-boundary errors $E_D$ (full Frobenius) and $E_{\mathrm{mix}}$ (off-diagonal cancellation) compare against Eq.~\eqref{eq:boundaryreference} on both the translation-invariant periodic Kuhn mesh (TI-Kuhn, where $E_{\mathrm{mix}} = 0$ identically) and the global-index wrap-seam mesh (Seam) for consistent ($M$) and lumped ($M_L$) mass matrices.}
\label{tab:lorentzjoint}
\setlength{\tabcolsep}{4.0pt}
\footnotesize
\begin{tabular}{rrrrrrrrrr}
\toprule
 & & \multicolumn{2}{c}{Bulk (Sec.~\ref{sec:lorentzproduct})} & \multicolumn{2}{c}{TI-Kuhn ($E_{\mathrm{mix}}=0$)} & \multicolumn{4}{c}{Seam-ordered mesh} \\
\cmidrule(lr){3-4}\cmidrule(lr){5-6}\cmidrule(lr){7-10}
$(N_t, N_x, N_y)$ & Simplices & $E_{\mathrm{lift}}$ & $E_{\mathrm{HW}}$ & $E_D^{\mathrm{cons}}$ & $E_D^{\mathrm{lump}}$ & $E_D^{\mathrm{cons}}$ & $E_{\mathrm{mix}}^{\mathrm{cons}}$ & $E_D^{\mathrm{lump}}$ & $E_{\mathrm{mix}}^{\mathrm{lump}}$ \\
\midrule
$(4,3,3)$   &   2,592 & 0.1628 &  8.034 & 0.01444 & 0.34232 & 0.08115 & 0.06374 & 0.33170 & 0.01044 \\
$(6,4,4)$   &   9,216 & 0.0958 & 11.820 & 0.00214 & 0.16813 & 0.05337 & 0.03249 & 0.16062 & 0.00752 \\
$(8,5,5)$   &  24,000 & 0.0605 & 14.540 & 0.00061 & 0.09799 & 0.03233 & 0.01988 & 0.09280 & 0.00521 \\
$(10,6,6)$  &  51,840 & 0.0366 & 16.003 & 0.00024 & 0.06376 & 0.02100 & 0.01355 & 0.06002 & 0.00375 \\
$(12,7,7)$  &  98,784 & 0.0239 & 16.861 & 0.00011 & 0.04468 & 0.01462 & 0.00987 & 0.04188 & 0.00280 \\
$(16,9,9)$  & 279,936 & 0.0122 & 17.762 & 0.00003 & 0.02536 & 0.00816 & 0.00592 & 0.02364 & 0.00173 \\
\bottomrule
\end{tabular}
\end{table*}

\subsection{Nonlinear strip stationary histories and seam sensitivity}
\label{sec:nonlinearstrip}

To probe finite-amplitude dynamics, we keep the strip-product triangulation at fixed proper step $\Delta t$ and transverse area $A_\perp$ while varying all interior longitudinal scales $a_j$ nonlinearly. At $\Lambda = 0$, the boundary-completed Einstein term cancels identically by the oriented boost sum, leaving the pure $R^2$ longitudinal equation $4R'' - R^2 = 0$ with $a'' = Ra/2$. Integrating from $(a, a', R, R') = (1, 0.15, 0.5, -0.1)$ at $t=0$ supplies the continuum reference and fixed endpoint data $(a, R)|_\partial$. Assembling the finite-amplitude mass matrix $M$ (or $M_L$) and interior boost load $b$, solving Eq.~\eqref{eq:mixsolve} for $z_I$, and locating stationary scales $a_j$ of
\begin{equation}\label{eq:nonlinmixed}
C_{D,h} = 2 z^T b - z^T M z - 8 A_\perp N_x [\eta z_B]_{\mathrm{ends}}
\end{equation}
preserves Lorentzian signature $(-,+,+,+)$ and nondegenerate subfaces everywhere, with interior gradient norms $< 1.2\times 10^{-10}$ and signed-Gram cross-checks agreeing to $6\times 10^{-13}$.

\begin{table}[!tb]
\centering
\caption{Nonlinear longitudinal stationary histories of Eq.~\eqref{eq:nonlinmixed} on representative grids ($N_t = 4, 8, 12$, selected from the first five grids of Table~\ref{tab:lorentzjoint}), comparing translation-invariant periodic Kuhn (TI-Kuhn) and global-index wrap-seam (Seam) meshes with consistent ($M$) and lumped ($M_L$) mass matrices. Reported are scaled relative $\ell^2$ scale errors ($10^4 e_a$), layer-mean curvature errors ($10^4 e_{\overline{R}}$), full nodal curvature errors ($e_R$), and peak pointwise errors ($e_{R,\max}$).}
\label{tab:nonlinearstrip}
\setlength{\tabcolsep}{3.6pt}
\footnotesize
\begin{tabular}{llrrrr}
\toprule
Mesh / Mass & $N_t$ & $10^4 e_a$ & $10^4 e_{\overline{R}}$ & $e_R$ & $e_{R,\max}$ \\
\midrule
TI-Kuhn ($M$)   &  4 & 0.737 & 0.606 & $6.06\times 10^{-5}$ & $8.3\times 10^{-5}$ \\
                &  8 & 0.243 & 0.243 & $2.43\times 10^{-5}$ & $3.2\times 10^{-5}$ \\
                & 12 & 0.121 & 0.128 & $1.28\times 10^{-5}$ & $1.7\times 10^{-5}$ \\
TI-Kuhn ($M_L$) & 12 & 0.104 & 0.125 & $1.25\times 10^{-5}$ & $1.7\times 10^{-5}$ \\
\midrule
Seam ($M$)      &  4 & 7.581 & 5.498 & 0.3230 & 0.9347 \\
                &  8 & 3.224 & 2.068 & 0.2292 & 1.0309 \\
                & 12 & 1.714 & 1.075 & 0.1716 & 1.0593 \\
Seam ($M_L$)    &  4 & 2.256 & 2.148 & 0.1004 & 0.3184 \\
                &  8 & 0.880 & 0.796 & 0.0689 & 0.3273 \\
                & 12 & 0.460 & 0.413 & 0.0512 & 0.3301 \\
\bottomrule
\end{tabular}
\end{table}

\begin{figure*}[!tb]
\centering
\includegraphics[width=0.84\textwidth]{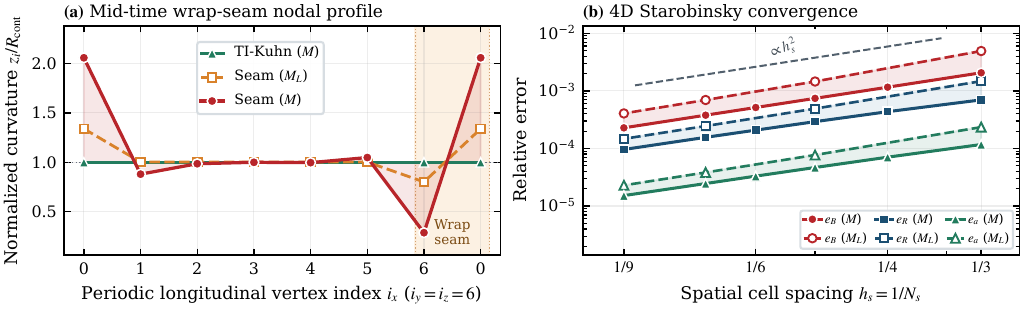}
\caption{Lorentzian nonlinear dynamics and cosmology benchmarks. (a) Mid-time ($t=0.5$) normalized nodal curvature $z_i/R_{\mathrm{cont}}$ along $(i_y = i_z = 6)$ on the $N_t=12$ strip (Table~\ref{tab:nonlinearstrip}): TI-Kuhn ($M$) is strictly uniform, whereas global-index sorting induces an $O(1)$ wrap-seam jump ($i_x = 6 \to 0$) in Seam ($M_L$) that consistent-mass inversion amplifies in Seam ($M$). (b) Second-order convergence in $h_s = 1/N_s$ for the 4D Lorentzian Starobinsky $R + \lambda R^2$ vacuum cosmology (Table~\ref{tab:starobinsky}), comparing $M$ and $M_L$.}
\label{fig:lorentzian_benchmarks}
\end{figure*}

Table~\ref{tab:nonlinearstrip} and Fig.~\ref{fig:lorentzian_benchmarks}(a) isolate the origin of pointwise nodal oscillations. On TI-Kuhn, spatial translation symmetry commutes with $M_{II}$ and uniform loads $b_I$, keeping $z_I$ constant per slice with zero intra-layer oscillation ($e_R = e_{\overline{R}} = 1.28\times 10^{-5}$ and $1.25\times 10^{-5}$ at $N_t = 12$). On the Seam mesh, global vertex sorting flips simplex diagonals along the periodic seam and induces a $1.68\times$ dual-volume jump under uniform triangle loads. Even strictly local mass lumping therefore retains an $O(1)$ seam peak ($e_{R,\max} = 0.330$, $e_R \propto N^{-1/2}$), while dense $M_{II}^{-1}$ amplifies it threefold ($e_{R,\max} = 1.059$, mass-weighted error $9.39\%$ at $N_t=12$) with damped ringing into the interior [Fig.~\ref{fig:lorentzian_benchmarks}(a)]. Pointwise $O(1)$ nodal residuals thus originate from dual-volume seam discontinuities rather than $M_{II}^{-1}$ alone, though lumping damps the secondary ringing.

On any smooth direct product of a connected two-dimensional Lorentzian base with a flat two-torus, the base trace and transverse $f(R)$ field equations~\cite{SotiriouFaraoni2010} read ($F = f'(R)$)
\begin{equation}\label{eq:productvacuum}
F R - f + \Box F = 0, \qquad -\tfrac{1}{2} f + \Box F = 0,
\end{equation}
forcing $2RF = f$, hence constant $R$, $\Box F = 0$, $f(R) = 0$ from the second equation, and thus uniquely $R = 0$ at $\Lambda = 0$ (excluding the nonzero root $R = -1/(3\lambda)$ of $2RF = f$). The strip trajectory of Table~\ref{tab:nonlinearstrip} is therefore a constrained minisuperspace test of the discrete mixed $R^2$ operator. Varying slab proper-time edges independently further exposes an $(N_t - 1)$-dimensional soft subspace aligned with approximate discrete time-reparametrization symmetry~\cite{BahrDittrichBroken2009}, documented in Supplemental Sec.~S5.

\subsection{Four-dimensional Lorentzian Starobinsky $R + \lambda R^2$ vacuum cosmology}
\label{sec:starobinsky}

To benchmark a genuine four-dimensional vacuum solution of $R + \lambda R^2$ gravity in which timelike rotation hinges and spacelike boost hinges couple simultaneously through $M^{-1}$, consider the spatially flat cosmological metric
\begin{equation}\label{eq:flrwmetric}
\dd s^2 = -\dd t^2 + a(t)^2(\dd x^2 + \dd y^2 + \dd z^2)
\end{equation}
on $[0,1] \times \mathbb{T}^3$. With Hubble rate $H = \dot{a}/a$ and scalar curvature $R = 6(\dot{H} + 2H^2)$, the vacuum $f(R) = R + \lambda R^2$ ($\Lambda = 0$) Starobinsky equations~\cite{Starobinsky1980,SotiriouFaraoni2010} read
\begin{align}\label{eq:starobinskypde}
\ddot{R} + 3H\dot{R} + \frac{R}{6\lambda} &= 0, \nonumber\\
3H^2(1 + 2\lambda R) + 6\lambda H\dot{R} - \frac{1}{2}\lambda R^2 &= 0,
\end{align}
while the boundary-completed continuum action bracket whose fixed-$(a,R)|_\partial$ variation yields the exact spatial equations is
\begin{equation}\label{eq:flrwcont}
B_{\mathrm{FLRW}} = \int_0^1 \!\left(-6 a \dot{a}^2 + \lambda a^3 R^2\right)\dd t - 12\lambda \bigl[a^2 \dot{a} R\bigr]_0^1.
\end{equation}
Fixing $\lambda = 0.2$ and initial data $a(0)=1$, $H(0)=0.25$, $R(0)=1.2$ determines $\dot{R}(0) = -0.445$ from the Friedmann constraint, yielding a smooth positive-curvature Starobinsky vacuum evolution across $t \in [0,1]$ ($a(1) = 1.303270$, $R(1) = 0.568063$, constraint and spatial residuals $< 9\times 10^{-15}$, exact bracket $B_* = -0.473250$).

We discretize $[0,1]\times\mathbb{T}^3$ into $N_t$ time slabs of proper step $\Delta t = 1/N_t$ and $N_s^3$ spatial cells per slab with spatial edge lengths $\ell_j = a_j/N_s$. Embedding each slab cell as a symmetric Minkowski four-frustum of height $\tau_j = \sqrt{\Delta t^2 + \frac{3}{4}(\ell_{j+1}-\ell_j)^2}$ (keeping all timelike corner edges at squared length $-\Delta t^2$) and subdividing it into 24 translation-invariant Kuhn four-simplices ($24 N_t N_s^3$ simplices total) maintains exact Lorentzian signature $(-,+,+,+)$ and non-null subfaces throughout. Because the proper slab step $\Delta t = 1/N_t$ is held fixed, the discrete stationarity equations vary only the spatial scale factors $a_j$, testing the spatial evolution equations while the Friedmann (lapse) constraint in Eq.~\eqref{eq:starobinskypde} enters through the continuum initial data rather than unconstrained timelike-edge variation (which requires explicit lapse gauge fixing, as noted in Secs.~\ref{sec:nonlinearstrip} and~\ref{sec:discussion}). Adjacent frusta meet across tilted timelike walls, activating nonzero timelike rotation deficits ($\propto 6a\dot{a}^2$) simultaneously with spacelike boost deficits ($\propto 6a^2\ddot{a}$) and spacelike boundary boosts ($\propto -6[a^2\dot{a}]_0^1$), all assembled via the unified Wick-continued dihedral angles of Sec.~\ref{sec:lorentzproduct} into $B_{\mathrm{mix},D} = B_0 + \lambda C_D$. Because spatial translation symmetry on $\mathbb{T}^3$ commutes with $M$, the full four-dimensional nodal system reduces algebraically to a one-dimensional layer system, verified directly against full four-dimensional simplicial assembly at $(4,3)$, $(6,4)$, and $(8,5)$ to $< 2.9\times 10^{-13}$ in action and nodal curvature.

\begin{table}[!tb]
\centering
\caption{Nonlinear stationary histories of the four-dimensional Lorentzian Starobinsky $R + \lambda R^2$ vacuum cosmology ($\lambda = 0.2$, $\Lambda = 0$) on $24 N_t N_s^3$ four-simplices (2,592 to 279,936 simplices), comparing consistent ($M$) and lumped ($M_L$) mass matrices ($e_B = |B-B_*|/|B_*|$; all gradient residuals $< 2\times 10^{-7}$, well below the $O(10^{-5})$ discretization errors so all reported digits are converged).}
\label{tab:starobinsky}
\setlength{\tabcolsep}{4.0pt}
\footnotesize
\begin{tabular}{lrrrrr}
\toprule
Mass & $(N_t, N_s)$ & $10^5 e_a$ & $10^4 e_R$ & $10^4 e_{R,\max}$ & $10^3 e_B$ \\
\midrule
$M$   & $(4,3)$  & 11.71 &  6.97 &  8.21 & 2.061 \\
      & $(6,4)$  &  7.06 &  4.35 &  4.94 & 1.158 \\
      & $(8,5)$  &  4.67 &  2.92 &  3.27 & 0.741 \\
      & $(10,6)$ &  3.31 &  2.08 &  2.33 & 0.514 \\
      & $(12,7)$ &  2.46 &  1.56 &  1.74 & 0.378 \\
      & $(16,9)$ &  1.52 &  0.96 &  1.06 & 0.228 \\
\midrule
$M_L$ & $(4,3)$  & 23.45 & 14.73 & 17.29 & 4.915 \\
      & $(8,5)$  &  7.70 &  4.91 &  5.53 & 1.453 \\
      & $(12,7)$ &  3.83 &  2.45 &  2.74 & 0.694 \\
      & $(16,9)$ &  2.29 &  1.47 &  1.62 & 0.406 \\
\bottomrule
\end{tabular}
\end{table}

Table~\ref{tab:starobinsky} and Fig.~\ref{fig:lorentzian_benchmarks}(b) confirm clean second-order convergence to the exact 4D Starobinsky vacuum solution across six joint refinements $N_t = 2(N_s - 1)$ up to $279{,}936$ simplices, measured in the dominant spatial spacing $h_s = 1/N_s$ ($e_B \propto h_s^{2.00}$, $e_a, e_R \propto h_s^{1.92\text{--}1.93}$). Consistent $P_1$ mass reaches $e_a = 1.52\times 10^{-5}$, $e_R = 9.63\times 10^{-5}$ ($e_{R,\max} = 1.06\times 10^{-4}$), and $e_B = 2.28\times 10^{-4}$, while mass lumping converges at second order in $h_s$ with errors $1.5\text{--}2.1\times$ larger. By contrast, $\Ccal_{\mathrm{HW}}$ on the exact continuum sample gives $3.463, 3.693, 3.808$ at $(4,3), (6,4), (8,5)$ against the bulk integral $1.1831$ (errors $192.7\% \to 221.9\%$, again a finite non-$R^2$ limit), whereas $C_D$ reaches $0.585\%$ already at $(8,5)$.

\section{Discussion and conclusion}
\label{sec:conclusions}

\subsection{Discussion}
\label{sec:discussion}

Across Euclidean and Lorentzian tests at fixed physical coupling, reproducing classical backgrounds---or even integrated curvature-square energies---does not guarantee consistent variational or coarse-grained dynamics. For the barycentric partition, the four-dimensional cubature identity~\eqref{eq:residual} separates $\Ccal_h^{\mathrm{HW}} - \Ccal_h^{\mathrm{lift}} \ge 0$ into a hinge-level variance over sectional curvatures and mesh anisotropy. Because individual hinge deficits probe sectional rather than scalar curvature, every tested direct hinge-squaring prescription (HW, Area, and Area$^2$) converges to a finite non-$R^2$ continuum limit with severe spurious TT/Weyl contamination, whereas summing deficits over each vertex star before squaring---under either consistent lifting or mass lumping---suppresses $\rho_{\mathrm{TT}}$ by four to five orders of magnitude.

Comparing consistent $P_1$ lifting against strictly local row-sum mass lumping clarifies a sharp accuracy--locality trade-off. Consistent lifting enforces exact $L^2(\dd V_h)$ projection, attains fourth-order axial accuracy, and beats mass lumping by $6\text{--}19\times$ on smooth conformal Hessians, nearly three orders of magnitude on translation-invariant Lorentzian mixed-boundary Hessians, and roughly $2\times$ on four-dimensional Starobinsky cosmology. Mass lumping avoids inverting $M$, suppresses TT mixing equally well, and damps secondary wrap-seam ringing, at the cost of $O(h^2)$ downward damping that breaks exact symmetric representability on the refined four-sphere (its smaller total Frobenius error at $n=8$ in Table~\ref{tab:tensorlinear} reflects accidental sign cancellation against oblique load overshoot). On the refined four-sphere, exact representability leaves $\SHW$ and $\Slift$ with identical backgrounds and first variations, yet eliminating the 30 interior edges generates a positive-semidefinite stiffness excess ($\Hred_{\mathrm{HW}} \succeq \Hred_{\mathrm{lift}}$) that suppresses static shape susceptibilities by up to $17.2\%$ and persists under finite asymmetric deformations, whereas $\Slump$ shifts the saddle and softens the response. Two structural limits further bound discrete $R^2$ gravity: inert subdivision of a fixed singular Regge metric drives $\Ccal_h^{\mathrm{lift}} = \Theta(h^{-2})$ (requiring a physical blocking or regularization scale, analogous to continuum conical-defect regularization~\cite{FursaevSolodukhin1995}), while one-sided Kuhn meshes suffer grid-cutoff Nyquist aliasing onto a vertex-displacement gauge mode without obstructing smooth convergence.

Keeping the nodal scalar $z$ uneliminated yields a strictly local auxiliary-field action whose boundary variation automatically implements the Dyer--Hinterbichler completion of $f(R)$ gravity~\cite{DyerHinterbichler2009}, recovering Lorentzian mixed-boundary Hessians to $0.003\%$ and four-dimensional Starobinsky cosmology at second order in $h_s$ while demonstrating that uniform dual-volume meshes are essential to avoid $O(1)$ wrap-seam nodal spikes. Our study is restricted to classical variational consistency, second variations, fixed proper-time lapse slicings in the cosmological benchmarks, and pure $R^2$ couplings. Three extensions follow naturally: (i) direct benchmarks against circumcentric/Voronoi dual-volume $R^2$ actions~\cite{McDonaldMiller2008,GentleEtAl2009} on distorted Euclidean and Lorentzian meshes to test whether dual orthogonality lowers oblique load residuals; (ii) combining the mixed action with explicit lapse gauge fixing for dynamical multi-slab evolution, resolving the time-reparametrization soft subspace in Supplemental Sec.~S5; and (iii) nonperturbative simplicial path-integral simulations testing how suppressing spurious TT/Weyl mixing modifies phase transitions and continuum scaling. In Euclidean path integrals, because $-\lambda z^T M z$ in Eq.~\eqref{eq:mixedaction} is negative definite for $\lambda > 0$, naive real-axis integration over $z$ is unbounded below; Euclidean simulations therefore require either integrating $z$ out into $+b^T M^{-1} b$ or rotating the auxiliary contour along the imaginary axis in a Hubbard--Stratonovich representation (which introduces a complex phase). From this perspective, the strictly local mass-lumped action $\Slump$ offers a practical trade-off for Euclidean Monte Carlo simulations: although it sacrifices the higher-order accuracy of consistent lifting on smooth classical Hessians, $\Ccal_h^{\mathrm{lump}} = b^T M_L^{-1} b \ge 0$ remains strictly local, bounded below with real positive weights, and suppresses spurious TT/Weyl contamination by the same four to five orders of magnitude.

\subsection{Conclusion}
\label{sec:conclusion}

We have established a consistent continuous piecewise-affine ($P_1$) auxiliary-field discretization of four-dimensional $R + \lambda R^2$ Regge gravity and benchmarked it against Hamber--Williams hinge-square actions and strictly local mass lumping in both Euclidean and Lorentzian signatures. Exact four-dimensional barycentric projection, flat-tensor and Fourier-spectrum analyses, refined four-sphere Schur-complement reductions, and real Lorentzian mixed-boundary and fixed-lapse Starobinsky cosmology tests collectively show that direct hinge squaring mixes $R^2$ with non-scalar Weyl/sectional curvature and artificially stiffens coarse-grained shape responses, whereas $P_1$ auxiliary-field lifting restores pure scalar-curvature variational dynamics, well-posed Dyer--Hinterbichler boundary completion, and clean continuum convergence whenever triangulation regularity and an explicit microscopic cutoff scale are maintained.

\appendix
\renewcommand{\theHequation}{A.\arabic{equation}}
\section{Technical derivations and exact certificates}
\label{app:technical}

\subsection{Four-dimensional barycentric projection and inert-subdivision scaling}
\label{app:proj_subdiv}

To derive the cubature identity~\eqref{eq:quadexact}--\eqref{eq:residual}, let a four-simplex $\sigma$ carry nodal $P_1$ values $v_i$ ($i=1,\dots,5$). Exact integration of quadratic polynomials over a four-simplex gives
\begin{equation}\label{eq:app_p1mass}
\frac{1}{V_\sigma}\int_\sigma v_h^2\,\dd V_h = \frac{1}{30}\left[\left(\sum_{i=1}^5 v_i\right)^2 + \sum_{i=1}^5 v_i^2\right].
\end{equation}
Summing the squared triangle-centroid averages $\overline{v}_f = (\sum_{i\in f} v_i)/3$ over all ten three-vertex faces $f \subset \sigma$, each $v_i^2$ appears in six triangles and each cross term $2 v_i v_j$ ($i<j$) appears in three triangles, yielding
\begin{align}\label{eq:app_hingesum}
\frac{1}{10}\sum_{f\subset\sigma}\overline{v}_f^{\,2}
&= \frac{6\sum_i v_i^2 + 6\sum_{i<j} v_i v_j}{90} \nonumber\\
&= \frac{1}{30}\left[\left(\sum_{i=1}^5 v_i\right)^2 + \sum_{i=1}^5 v_i^2\right],
\end{align}
which matches Eq.~\eqref{eq:app_p1mass} identically and proves $M = T_c^T W T_c$. Expanding the weighted least-squares residual in Eq.~\eqref{eq:residual} using $\int_f v_h\,\dd A = A_f\overline{v}_f$ yields $\Ccal_h^{\mathrm{HW}} - 2 b^T v + v^T M v$, whose unique minimizer is the Riesz solution $v = r$ of Eq.~\eqref{eq:mass}. Setting $v_h = 1$ gives integral conservation $\int_{\mathcal{K}_h} R_h^{\mathrm{lift}}\,\dd V_h = \sum_f \mu_f$, and $M \succ 0$ forces $r = 0$ on flat complexes ($b=0$).

To establish the inert-subdivision scaling~\eqref{eq:codimscale} of Sec.~\ref{sec:subdivision}, consider a nested inert sequence $\mathcal{K}_0 \prec \mathcal{K}_1 \prec \cdots$ preserving $\dd V_h$ and $\mu(v) = 2\sum_f \delta_f \int_f v\,\dd A$, with $W_0 \subset W_1 \subset \cdots$ and mesh diameters $h \to 0$. Uniform boundedness $\Ccal_j \le C$ would imply $|\mu(\phi)| \le \sqrt{C}\|\phi\|_{L^2(\dd V_h)}$ in the limit, contradicting the codimension-two support of any nonzero $\mu$. For a shape-regular, locally quasi-uniform refinement around an isolated subtriangle $U \subset f$ with $\delta_f \ne 0$, choosing $v_h \in W_h$ equal to $1$ on a compactly contained patch $U_0 \Subset U$ and $0$ outside its normal one-ring of thickness $h$ gives $\|v_h\|_{L^2(\dd V_h)}^2 \le C_1 h^2$ and $\int_f v_h\,\dd A \ge a_0 > 0$, whence
\begin{equation}\label{eq:codimproof}
\Ccal_h^{\mathrm{lift}} = \sup_{0\ne v\in W_h}\frac{|\mu(v)|^2}{\|v\|_{L^2(\dd V_h)}^2} \ge \frac{4\delta_f^2 a_0^2}{C_1 h^2}.
\end{equation}
Under global shape-regularity and quasi-uniformity, scaling the simplex polynomial trace inequality gives $\|v_h\|_{L^2(f')}^2 \le C h^{-2}\|v_h\|_{L^2(\sigma(f'))}^2$ on each refined triangle $f' \subset f$. Because each four-simplex contains at most ten triangles, summing over all hinges yields $\|v_h\|_{L^2(\cup f)} \le C' h^{-1}\|v_h\|_{L^2(\dd V_h)}$, establishing the matching upper bound $\Ccal_h^{\mathrm{lift}} \le C'' h^{-2}$ by Cauchy--Schwarz and hence $\Ccal_h^{\mathrm{lift}} = \Theta(h^{-2})$.

\subsection{Differentiated energy-error budget and stationary-point stability}
\label{app:errorbudget}

Consider a smooth one-parameter admissible geometric path $q(t)$ on a closed Euclidean complex with $M(t) \succ 0$, load $b(t)$, nodal reference $c(t) \in \mathbb{R}^{N_v}$, and target integral $I_*(t)$. Writing $E(t) = b^T M^{-1} b - I_*$, $e_b = b - Mc$, $e = M^{-1} e_b$, and $E_{\mathrm{ref}} = c^T M c - I_*$, differentiating Eq.~\eqref{eq:signedbudget} using $\dd M^{-1}/\dd t = -M^{-1}\dot{M} M^{-1}$ yields
\begin{equation}\label{eq:forcebudget}
\dot{E} = \dot{E}_{\mathrm{ref}} + 2\dot{c}^T e_b + 2c^T \dot{e}_b + 2\dot{e}_b^T M^{-1} e_b - e^T \dot{M} e,
\end{equation}
where $\dot{e}_b = \dot{b} - \dot{M} c - M\dot{c}$. Setting $\eta = (e_b^T M^{-1} e_b)^{1/2}$, $\zeta = (\dot{e}_b^T M^{-1} \dot{e}_b)^{1/2}$, $\|v\|_M^2 = v^T M v$, and $K_M = \|M^{-1/2}\dot{M} M^{-1/2}\|_2$, Cauchy--Schwarz yields
\begin{equation}\label{eq:forcebound}
|\dot{E}| \le |\dot{E}_{\mathrm{ref}}| + 2\|\dot{c}\|_M \eta + 2\|c\|_M \zeta + 2\zeta\eta + K_M\eta^2.
\end{equation}
Variational consistency therefore requires controlling the derivative load discrepancy $\dot{e}_b$ and $\dot{E}_{\mathrm{ref}}$ separately from the static defect $e_b$.

To certify a nearby stationary geometry from a small gradient residual, let $B(q)$ be a $C^2$ action bracket with $g = \nabla B$, $H = \nabla^2 B$, and $\varepsilon = \|g(q_0)\|_2$ at $q_0$. Suppose $\|H(q_0)^{-1}\|_2 \le m^{-1}$ ($m>0$) and $\|H(q) - H(q_0)\|_2 \le L\|q - q_0\|_2$ on the closed admissible ball $\overline{B}_R(q_0)$ of radius $R = 2\varepsilon/m$. Whenever $4L\varepsilon < m^2$, the Newton map $\mathcal{N}(q) = q - H(q_0)^{-1} g(q)$ obeys $\|D\mathcal{N}\|_2 \le 2L\varepsilon/m^2 < 1/2$ and maps $\overline{B}_R(q_0)$ into itself, guaranteeing a unique stationary point $q_h \in \overline{B}_R(q_0)$ with $\|q_h - q_0\|_2 \le 2\varepsilon/m$. For the 45-edge stationary four-sphere of Sec.~\ref{sec:schur} ($\Lambda=1, \lambda=10^{-4}$), direct evaluation yields $m = 70.4145$, $\varepsilon = 3.01\times 10^{-12}$, and $L \approx 5.29\times 10^3$, giving $4L\varepsilon/m^2 \approx 1.29\times 10^{-11} \ll 1$ and certifying a unique stationary geometry within relative radius $R = 8.56\times 10^{-14}$.

\subsection{Schur-complement stiffness ordering and exact-arithmetic rank certificate}
\label{app:rankcert}

To derive the coarse-grained stiffness relations~\eqref{eq:innerupdate}--\eqref{eq:reducedbounds} of Sec.~\ref{sec:schur}, write $q_I = L_{\mathrm{lift}} q_O + y$ at an exactly represented common stationary configuration where $P \equiv H_{\mathrm{lift},II} \succ 0$ and $H_{\mathrm{HW}} = H_{\mathrm{lift}} + \lambda D^T D$ with $D = (D_O, D_I)$ and $F = D_O + D_I L_{\mathrm{lift}}$. Because $L_{\mathrm{lift}}$ eliminates the cross term in the lift quadratic form, minimizing the HW quadratic form over $q_I$ gives
\begin{equation}\label{eq:app_schurmin}
q_O^T\bigl(\Hred_{\mathrm{HW}} - \Hred_{\mathrm{lift}}\bigr)q_O = \min_{y}\left\{ y^T P y + \lambda\|F q_O + D_I y\|^2 \right\}.
\end{equation}
Stationarity with respect to $y$ yields the unique minimizer $y_* = -\lambda(P + \lambda D_I^T D_I)^{-1} D_I^T F q_O$, which is equivalent to the inner-edge response update~\eqref{eq:innerupdate}. Substituting $y_*$ back into Eq.~\eqref{eq:app_schurmin} and applying the Woodbury matrix inversion identity proves Eq.~\eqref{eq:reducedgap}. Since every eigenvalue of $I + \lambda D_I P^{-1} D_I^T$ lies in $[1, \gamma]$ with $\gamma = 1 + \lambda\|D_I\|_2^2/\mu_{\min}(P)$, the two-sided bounds~\eqref{eq:reducedbounds} follow immediately.

To establish that the upper bound $\mathrm{rank}(H_G) \le 33$ in Sec.~\ref{sec:symmetrycore} is attained on the refined four-sphere, evaluate the quotient matrix $LJ$ at the equilateral point $\beta=1$, where rows of $L$ span the left nullspace of $T_c$. With hinge valence $m_f$, common triangle area $A$, simplex volume $V$, and dihedral angle $\theta = \arccos(1/4)$, differentiating $\Rcal_f = 2A_f\delta_f/\Vcal_f$ ($\Vcal_f = m_f V/10$) in relative edge coordinates yields
\begin{equation}\label{eq:regularjac}
\frac{J_{fe}}{20 A / V} = \frac{1}{m_f}\left[(2\pi - m_f\theta) b_{fe} + \frac{4}{\sqrt{15}} z_{fe}\right],
\end{equation}
where $b_{fe} = \frac{2}{3}\mathbf{1}_{e\subset f} - \frac{2}{5m_f} n_{fe}$, $n_{fe}$ counts simplices containing both $f$ and $e$, and $z_{fe}$ sums the dihedral-cosine derivatives over simplices incident on $f$. Because the inverse Gram matrix of the unit regular four-simplex is $2I - \frac{2}{5}\mathbf{1}\mathbf{1}^T$, all $z_{fe}$ are exact rational numbers, making $LJ/(20 A/V)$ a rational linear combination of $\pi$, $\theta$, and $1/\sqrt{15}$. Extracting a $33\times 33$ minor $D_1$ and enclosing the three constants in 20-digit rational intervals via Machin's series, the arcsine series, and integer square-root brackets yields an invertible rational midpoint $D_0$ obeying in exact rational arithmetic
\begin{equation}\label{eq:rankcert}
\|D_0^{-1}\|_\infty \|D_1 - D_0\|_\infty < 1.07\times 10^{-16} < 1.
\end{equation}
By the Neumann criterion, $D_1$ is strictly nonsingular at $\beta=1$, proving $\mathrm{rank}(H_G) = 33$. Since the minor is real analytic on $\beta > \sqrt{3/8}$ and scale-invariant in $\ell$, rank $33$ holds generically across the two-orbit family.

Finally, along a $C^3$ path $q(\varepsilon)$ through exact representability with $\dot{\Rcal}_0 \in \mathrm{ran}(T_c)$ (so $p \in \ker H_G$), every weighted projector annihilates both $\Rcal_0$ and $\dot{\Rcal}_0$, producing the leading quartic gap
\begin{equation}\label{eq:quarticgap}
G(q(\varepsilon)) = \frac{\varepsilon^4}{4}\|(I-\Pi_0)\ddot{\Rcal}_0\|_{W_0}^2 + O(\varepsilon^5).
\end{equation}
Along a non-orbit null direction in the $\chi=9$ standard sector at $\beta = 0.706877$, the symmetrized gap $G_{\mathrm{av}}(\varepsilon) = \frac{1}{2}[G(q(\varepsilon)) + G(q(-\varepsilon))]$ gives first-order residual norm $4.56\times 10^{-14}$ and derivative-predicted quartic coefficient $125.93070$, matching direct finite-amplitude evaluations $G_{\mathrm{av}}/\varepsilon^4 = 126.43073, 126.05559, 125.96192, 125.93850$ at $\varepsilon = 0.02, 0.01, 0.005, 0.0025$ to $6.20\times 10^{-5}$ (Supplemental Sec.~S4).

\begin{acknowledgements}
This research was supported by the National Key Research and Development Program of China (Grant No.~2022YFC2205202), the Major Science and Technology Special Project of Xinjiang Uygur Autonomous Region (Grant No.~2022A03013-1), and the National Natural Science Foundation of China (Grant Nos.~12041304, 12288102, 12373114, and 12003009).
\end{acknowledgements}

\medskip
\noindent\textbf{Data availability.} The Supplemental Material document (extended tables, proofs, and script index) is provided as an ancillary file; full verification scripts and data are archived in the journal Supplemental Material and available upon request. No observational data were used.

\medskip
\noindent\textbf{Competing interests.} The authors declare no competing financial or non-financial interests relevant to this article.

\medskip
\noindent\textbf{Declaration of AI and AI-assisted technologies.}
During the preparation of this work, the AI tool Gemini of Google was used to assist with language polishing, improving readability, and streamlining the structural presentation of the manuscript. The authors independently carried out and verified all theoretical derivations, numerical computations, and physical analyses, carefully reviewed and edited the final text, and take full responsibility for the integrity and accuracy of the published work.

\bibliographystyle{spphys}
\bibliography{references}

\begin{thebibliography}{10}
\providecommand{\url}[1]{{#1}}
\providecommand{\urlprefix}{URL }
\expandafter\ifx\csname urlstyle\endcsname\relax
  \providecommand{\doi}[1]{DOI \discretionary{}{}{}#1}\else
  \providecommand{\doi}{DOI \discretionary{}{}{}\begingroup \urlstyle{rm}\Url}\fi

\bibitem{Regge1961}
T.~Regge, Nuovo Cimento \textbf{19}, 558 (1961)

\bibitem{WilliamsTuckey1992}
R.M. Williams, P.A. Tuckey, Class. Quantum Grav. \textbf{9}, 1409 (1992)

\bibitem{ReggeWilliams2000}
T.~Regge, R.M. Williams, J. Math. Phys. \textbf{41}, 3964 (2000)

\bibitem{Stelle1977}
K.S. Stelle, Phys. Rev. D \textbf{16}, 953 (1977)

\bibitem{Starobinsky1980}
A.A. Starobinsky, Phys. Lett. B \textbf{91}, 99 (1980)

\bibitem{RocekWilliams1981}
M.~Ro{\v c}ek, R.M. Williams, Phys. Lett. B \textbf{104}, 31 (1981)

\bibitem{HamberWilliams1984}
H.W. Hamber, R.M. Williams, Nucl. Phys. B \textbf{248}, 392 (1984).
\newblock [Erratum: Nucl. Phys. B \textbf{260}, 747 (1985)]

\bibitem{HamberWilliams1985}
H.W. Hamber, R.M. Williams, Phys. Lett. B \textbf{157}, 368 (1985)

\bibitem{Berg1985}
B.~Berg, Phys. Rev. Lett. \textbf{55}, 904 (1985)

\bibitem{Berg1986}
B.~Berg, Phys. Lett. B \textbf{176}, 39 (1986)

\bibitem{HamberWilliams1986}
H.W. Hamber, R.M. Williams, Nucl. Phys. B \textbf{269}, 712 (1986)

\bibitem{HamberReview2009}
H.W. Hamber, Gen. Relativ. Gravit. \textbf{41}, 817 (2009)

\bibitem{HamberBook2009}
H.W. Hamber, \emph{Quantum Gravitation: The Feynman Path Integral Approach} (Springer, Berlin, Heidelberg, 2009)

\bibitem{SotiriouFaraoni2010}
T.P. Sotiriou, V.~Faraoni, Rev. Mod. Phys. \textbf{82}, 451 (2010)

\bibitem{DeFeliceTsujikawa2010}
A.~De~Felice, S.~Tsujikawa, Living Rev. Relativ. \textbf{13}, 3 (2010)

\bibitem{NojiriOdintsov2011}
S.~Nojiri, S.D. Odintsov, Phys. Rep. \textbf{505}, 59 (2011)

\bibitem{CheegerMullerSchrader1984}
J.~Cheeger, W.~M{\"u}ller, R.~Schrader, Commun. Math. Phys. \textbf{92}, 405 (1984)

\bibitem{Loll1998}
R.~Loll, Living Rev. Relativ. \textbf{1}, 13 (1998)

\bibitem{AmbjornEtAl2012}
J.~Ambj{\o}rn, A.~G{\"o}rlich, J.~Jurkiewicz, R.~Loll, Phys. Rep. \textbf{519}, 127 (2012)

\bibitem{Loll2020}
R.~Loll, Class. Quantum Grav. \textbf{37}, 013002 (2020)

\bibitem{Eliezer1989}
D.~Eliezer, Nucl. Phys. B \textbf{319}, 667 (1989)

\bibitem{McDonaldMiller2008}
J.R. McDonald, W.A. Miller, Class. Quantum Grav. \textbf{25}, 195017 (2008)

\bibitem{GentleEtAl2009}
A.P. Gentle, A.~Kheyfets, J.R. McDonald, W.A. Miller, Class. Quantum Grav. \textbf{26}, 015005 (2009)

\bibitem{Christiansen2011}
S.H. Christiansen, Numer. Math. \textbf{119}, 613 (2011)

\bibitem{Gawlik2020}
E.S. Gawlik, SIAM J. Numer. Anal. \textbf{58}, 1801 (2020)

\bibitem{Christiansen2024}
S.H. Christiansen, IMA J. Numer. Anal. \textbf{44}, 2698 (2024)

\bibitem{GopalakrishnanEtAl2024}
J.~Gopalakrishnan, M.~Neunteufel, J.~Sch{\"o}berl, M.~Wardetzky, Results Appl. Math. \textbf{24}, 100511 (2024)

\bibitem{GawlikNeunteufel2025}
E.S. Gawlik, M.~Neunteufel, Math. Comput. \textbf{94}, 2685 (2025)

\bibitem{GawlikNeunteufel2026}
E.S. Gawlik, M.~Neunteufel, IMA J. Numer. Anal. \textbf{46}, 500 (2026)

\bibitem{Brewin1998}
L.~Brewin, Class. Quantum Grav. \textbf{15}, 3085 (1998)

\bibitem{Gentle2002}
A.P. Gentle, Gen. Relativ. Gravit. \textbf{34}, 1701 (2002)

\bibitem{York1972}
J.W. York, Phys. Rev. Lett. \textbf{28}, 1082 (1972)

\bibitem{GibbonsHawking1977}
G.W. Gibbons, S.W. Hawking, Phys. Rev. D \textbf{15}, 2752 (1977)

\bibitem{HartleSorkin1981}
J.B. Hartle, R.~Sorkin, Gen. Relativ. Gravit. \textbf{13}, 541 (1981)

\bibitem{DyerHinterbichler2009}
E.~Dyer, K.~Hinterbichler, Phys. Rev. D \textbf{79}, 024028 (2009)

\bibitem{GuarnizoCastanedaTejeiro2010}
A.~Guarnizo, L.~Casta{\~n}eda, J.M. Tejeiro, Gen. Relativ. Gravit. \textbf{42}, 2713 (2010)

\bibitem{BarrettRocekWilliams1999}
J.W. Barrett, M.~Ro{\v c}ek, R.M. Williams, Class. Quantum Grav. \textbf{16}, 1373 (1999)

\bibitem{DittrichFreidelSpeziale2007}
B.~Dittrich, L.~Freidel, S.~Speziale, Phys. Rev. D \textbf{76}, 104020 (2007)

\bibitem{BahrDittrichBroken2009}
B.~Bahr, B.~Dittrich, Class. Quantum Grav. \textbf{26}, 225011 (2009)

\bibitem{BahrDittrichImproved2009}
B.~Bahr, B.~Dittrich, Phys. Rev. D \textbf{80}, 124030 (2009)

\bibitem{BahrDittrichAngle2010}
B.~Bahr, B.~Dittrich, New J. Phys. \textbf{12}, 033010 (2010)

\bibitem{DittrichSteinhaus2014}
B.~Dittrich, S.~Steinhaus, New J. Phys. \textbf{16}, 123041 (2014)

\bibitem{DittrichKaminskiSteinhaus2014}
B.~Dittrich, W.~Kami{\'n}ski, S.~Steinhaus, Class. Quantum Grav. \textbf{31}, 245009 (2014)

\bibitem{AsanteDittrichHaggard2018}
S.K. Asante, B.~Dittrich, H.M. Haggard, Class. Quantum Grav. \textbf{35}, 135009 (2018)

\bibitem{FursaevSolodukhin1995}
D.V. Fursaev, S.N. Solodukhin, Phys. Rev. D \textbf{52}, 2133 (1995)

\bibitem{Sorkin1975}
R.~Sorkin, Phys. Rev. D \textbf{12}, 385 (1975)

\bibitem{Sorkin2019}
R.D. Sorkin, arXiv:1908.10022 [gr-qc]  (2019)

\bibitem{AsanteDittrichPadua2021}
S.K. Asante, B.~Dittrich, J.~Padua-Arg{\"u}elles, Class. Quantum Grav. \textbf{38}, 195002 (2021)

\bibitem{JercherSteinhaus2024}
A.F. Jercher, S.~Steinhaus, Class. Quantum Grav. \textbf{41}, 105008 (2024)

\bibitem{GaoWangAndrade2026}
Z.~Gao, H.~Wang, L.C. {Garcia de Andrade}, Phys. Rev. D  (2026).
\newblock \doi{10.1103/t5lg-vlyr}.
\newblock In press

\bibitem{RocekWilliams1984}
M.~Ro{\v c}ek, R.M. Williams, Z. Phys. C \textbf{21}, 371 (1984)

\bibitem{Sagan2001}
B.E. Sagan, \emph{The Symmetric Group: Representations, Combinatorial Algorithms, and Symmetric Functions}, 2nd edn. (Springer, New York, 2001)

\end{thebibliography}

\end{document}